\PassOptionsToPackage{unicode}{hyperref}
\PassOptionsToPackage{hyphens}{url}
\PassOptionsToPackage{dvipsnames,svgnames,x11names}{xcolor}
\documentclass[
  10pt,
]{article}
\usepackage{amsmath,amssymb}
\usepackage{iftex}
\ifPDFTeX
  \usepackage[T1]{fontenc}
  \usepackage[utf8]{inputenc}
  \usepackage{textcomp} 
\else 
  \usepackage{unicode-math} 
  \defaultfontfeatures{Scale=MatchLowercase}
  \defaultfontfeatures[\rmfamily]{Ligatures=TeX,Scale=1}
\fi
\usepackage{lmodern}
\ifPDFTeX\else
\fi
\IfFileExists{upquote.sty}{\usepackage{upquote}}{}
\IfFileExists{microtype.sty}{
  \usepackage[]{microtype}
  \UseMicrotypeSet[protrusion]{basicmath} 
}{}
\makeatletter
\@ifundefined{KOMAClassName}{
  \IfFileExists{parskip.sty}{%
    \usepackage{parskip}
  }{
    \setlength{\parindent}{0pt}
    \setlength{\parskip}{6pt plus 2pt minus 1pt}}
}{
  \KOMAoptions{parskip=half}}
\makeatother
\usepackage{xcolor}
\usepackage[margin=0.85in]{geometry}
\usepackage{color}
\usepackage{fancyvrb}

\DefineVerbatimEnvironment{Highlighting}{Verbatim}{commandchars=\\\{\}}
\newenvironment{Shaded}{}{}

\newcommand{\AttributeTok}[1]{\textcolor[rgb]{0.49,0.56,0.16}{#1}}

\newcommand{\BuiltInTok}[1]{\textcolor[rgb]{0.00,0.50,0.00}{#1}}

\newcommand{\ExtensionTok}[1]{#1}

\newcommand{\KeywordTok}[1]{\textcolor[rgb]{0.00,0.44,0.13}{\textbf{#1}}}
\newcommand{\NormalTok}[1]{#1}

\usepackage{longtable,booktabs,array}
\usepackage{calc} 
\usepackage{etoolbox}
\makeatletter
\patchcmd\longtable{\par}{\if@noskipsec\mbox{}\fi\par}{}{}
\makeatother
\IfFileExists{footnotehyper.sty}{\usepackage{footnotehyper}}{\usepackage{footnote}}
\makesavenoteenv{longtable}
\providecommand{\tightlist}{%
  \setlength{\itemsep}{0pt}\setlength{\parskip}{0pt}}
\usepackage{needspace}
\usepackage{fvextra}
\usepackage{newunicodechar}
\usepackage{seqsplit}
\usepackage{xcolor}
\usepackage{tikz}
\definecolor{accent}{RGB}{28,69,135}
\fvset{breaklines=true,breakanywhere=true,fontsize=\scriptsize}
\newunicodechar{⊔}{\ensuremath{\sqcup}}
\DefineVerbatimEnvironment{Highlighting}{Verbatim}{commandchars=\\\{\},fontsize=\scriptsize,breaklines=true,codes={\catcode`⊔=13\relax}}
\ifLuaTeX
  \usepackage{selnolig}  
\fi
\IfFileExists{bookmark.sty}{\usepackage{bookmark}}{\usepackage{hyperref}}
\IfFileExists{xurl.sty}{\usepackage{xurl}}{} 
\hypersetup{
  colorlinks=true,
  linkcolor={accent},
  filecolor={Maroon},
  citecolor={Blue},
  urlcolor={accent},
  pdfcreator={LaTeX via pandoc}}

\author{}
\date{}

\begin{document}

\hypertarget{unbounded-cost-ratio-gaps-and-costgain-separation-for-greedy-kirchhoff-index-edge-augmentation}{%
\section{Unbounded Cost-Ratio Gaps and Cost--Gain Separation for Greedy
Kirchhoff-Index Edge
Augmentation}\label{unbounded-cost-ratio-gaps-and-costgain-separation-for-greedy-kirchhoff-index-edge-augmentation}}

\textbf{Author:} Nikola Balic\\
\textbf{Affiliation:} Faculty of Science, University of Split\\
\textbf{Date:} December 9, 2026

\needspace{7\baselineskip}

\begin{center}\rule{0.5\linewidth}{0.5pt}\end{center}

\needspace{6\baselineskip}

\hypertarget{abstract}{%
\subsection{Abstract}\label{abstract}}

Kirchhoff-index edge augmentation adds \(k\) missing edges to a
connected unweighted graph to minimize its total effective resistance.
For every fixed budget \(k\ge 2\), we construct a family on which exact
greedy has an unbounded final-cost approximation factor. The gap holds
for every tie-breaking rule and persists when the remaining \(k-1\)
edges are chosen optimally after the first greedy edge.

On this family, the cost ratio (optimal cost divided by greedy cost) is
\(\Theta(n^{-1/10})\) for each fixed \(k\). At the same time, greedy
captures a fraction of the optimal reduction that tends to one. Theorems
1--2 and Corollary 1 are verified in Lean 4. Exact computations also
give smaller counterexamples, including a \(7{,}925\)-vertex graph with
\(k=3\) on which the cost ratio is less than \(0.221\).

\needspace{7\baselineskip}

\begin{center}\rule{0.5\linewidth}{0.5pt}\end{center}

\needspace{6\baselineskip}

\hypertarget{introduction}{%
\subsection{1. Introduction}\label{introduction}}

Let \(G = (V, E)\) be a finite, simple, connected, unweighted undirected
graph on \(n = |V| \ge 2\) vertices with combinatorial Laplacian
\(L_G = D_G - A_G\) and Moore--Penrose pseudoinverse \(L_G^+\). The
\emph{effective resistance} between vertices \(u, v \in V\) is
\(R_G(u, v) = (e_u - e_v)^\top L_G^+ (e_u - e_v)\), and the
\emph{Kirchhoff index} (total effective resistance) of \(G\) is
\[K(G) = \sum_{\{u, v\} \subseteq V} R_G(u, v) = n \operatorname{tr}(L_G^+) = n \sum_{i=2}^{n} \frac{1}{\lambda_i(L_G)},\]
where
\(0 = \lambda_1(L_G) < \lambda_2(L_G) \le \dots \le \lambda_n(L_G)\) are
the Laplacian eigenvalues (Klein and Randić, 1993; Ghosh, Boyd, and
Saberi, 2008).

Let \(C(G) = \binom{V}{2} \setminus E\) be the global set of missing
edges of \(G\). For an integer budget \(0 \le k \le |C(G)|\), the
\emph{global Kirchhoff-index edge augmentation problem} asks for a
subset \(S \subseteq C(G)\) of size \(|S| = k\) minimizing \(K(G + S)\),
with optimal cost
\[O(G, k) = \min_{\substack{S \subseteq C(G) \\ |S| = k}} K(G + S).\]
Kooij and Achterberg (2023) proved that computing \(O(G, k)\) is
NP-hard.

The standard heuristic is \emph{exact marginal-gain greedy
augmentation}: starting from \(G_0 = G\), at each step
\(t = 1, \dots, k\), select an edge \(e_t \in C(G_{t-1})\) maximizing
the exact reduction \(K(G_{t-1}) - K(G_{t-1} + e_t)\) (equivalently
minimizing \(K(G_{t-1} + e_t)\)), and set \(G_t = G_{t-1} + e_t\). Write
\(\mathcal{T}(G, k)\) for the set of all valid \(k\)-step exact greedy
traces \(T = (e_1, \dots, e_k)\), and \(Q(T) = K(G + T)\) for the final
Kirchhoff index of trace \(T\). For \(k = 1\), exactness
(\(Q(T) = O(G, 1)\) for every \(T \in \mathcal{T}(G, 1)\)) follows
immediately from the definition of greedy
(\texttt{greedy\_optimal\_k1}).

Two distinct approximation ratios are studied in the literature:

\begin{itemize}
\tightlist
\item
  \textbf{Cost ratio:}
  \[\eta(G, k, T) = \frac{O(G, k)}{Q(T)} \in (0, 1],\] whose reciprocal
  \(Q(T) / O(G, k) = 1 / \eta(G, k, T)\) is the multiplicative
  approximation factor for minimizing \(K\). To account for tie-breaking
  among equal-gain edges, define the best-tie and worst-tie cost ratios
  \[\eta_{\mathrm{best}}(G, k) = \max_{T \in \mathcal{T}(G, k)} \eta(G, k, T), \qquad \eta_{\mathrm{worst}}(G, k) = \min_{T \in \mathcal{T}(G, k)} \eta(G, k, T).\]
\item
  \textbf{Gain ratio} (reduction ratio, defined whenever
  \(K(G) > O(G, k)\)):
  \[\rho(G, k, T) = \frac{K(G) - Q(T)}{K(G) - O(G, k)} \in [0, 1].\]
\end{itemize}

Both ratios rank feasible edge sets the same way on a fixed graph and
budget. The excess final cost \(Q(T)-O(G,k)\) enters the gain ratio as
\[1-\rho(G,k,T)=\frac{Q(T)-O(G,k)}{K(G)-O(G,k)}.\] Theorem 2 shows that
this excess can be small compared with the available gain even when
\(Q(T)/O(G,k)\) grows without bound.

For any feasible competing set \(W \subseteq C(G)\) with \(|W| = k\),
optimality gives \(0 < O(G, k) \le K(G + W)\). Whenever
\(K(G) > K(G + W)\), this yields a rigorous upper bound on \(\eta\) and
a two-sided sandwich on \(\rho\) without solving the NP-hard optimum:
\[\eta(G, k, T) \le U(G, k, T, W) := \frac{K(G + W)}{Q(T)},\]
\[1 - \frac{Q(T)}{K(G)} < \rho(G, k, T) \le \rho_W(G, k, T, W) := \frac{K(G) - Q(T)}{K(G) - K(G + W)}.\]
The lower bound \(1 - Q(T)/K(G) < \rho(G, k, T)\) follows directly from
\(0 < O(G, k) \implies K(G) - O(G, k) < K(G)\), whereas \(\rho_W\) is an
\textbf{upper} bound on \(\rho\) and cannot by itself certify that
\(\rho\) stays large.

\needspace{4\baselineskip}

\hypertarget{main-results}{%
\subsubsection{1.1 Main results}\label{main-results}}

\textbf{Theorem 1 (Unbounded cost-ratio gap for every fixed
\(k \ge 2\)).} \emph{For every integer \(k \ge 2\) and every integer
\(d \ge 50\), there exist a finite, simple, connected graph \(G_{k,d}\)
on \(n = k d^{10} + 2 d^2 + 2 d^5 + k d + k d^6\) vertices and a
feasible \(k\)-edge augmentation \(W_{k,d} \subseteq C(G_{k,d})\) such
that \(\mathcal{T}(G_{k,d}, k)\) is nonempty, and every valid \(k\)-step
exact greedy trace \(T \in \mathcal{T}(G_{k,d}, k)\) satisfies}
\[d \cdot K(G_{k,d} + W_{k,d}) \le (2k + 3) \cdot Q(T)\] \emph{with no
restriction on \(k\) relative to \(d\), giving
\(\eta_{\mathrm{best}}(G_{k,d}, k) \le (2k + 3) / d = O(k^{11/10} n^{-1/10})\).}

\emph{In particular, for every fixed budget \(k \ge 2\) (already at
\(k = 2\)),}
\[\inf_{G} \eta_{\mathrm{best}}(G, k) = \inf_{G} \eta_{\mathrm{worst}}(G, k) = 0,\]
\emph{so no universal positive constant \(c > 0\) satisfies
\(O(G, k) \ge c \cdot Q(T)\), even under the most favorable tie-breaking
policy.}

Because our lower bound on \(Q(T)\) depends only on the first greedy
edge and holds for \textbf{arbitrary} choices of the remaining \(k - 1\)
edges, the same construction proves a stronger algorithmic barrier:

\textbf{Corollary 1 (Failure of optimal continuation after a greedy
first step).} \emph{For every \(k \ge 2\), every \(d \ge 50\), every
valid first greedy edge \(e_1\) on \(G_{k,d}\), and every
\((k - 1)\)-edge set \(E_{\mathrm{rest}}\) (whether chosen greedily,
optimally, or adversarially),}
\[d \cdot K(G_{k,d} + W_{k,d}) \le (2k + 3) \cdot K(G_{k,d} + e_1 + E_{\mathrm{rest}}).\]
\emph{Thus any algorithm that commits to a single-edge optimum at Step 1
has unbounded worst-case cost ratio for every fixed \(k \ge 2\), even if
it solves the remaining \((k - 1)\)-edge subproblem to exact
optimality.}

Finally, applying edge monotonicity \(Q(T) \le K(G_{k,d} + e_1)\) and
bounding \(K(G_{k,d})\) from below and \(K(G_{k,d} + e_1)\) from above
proves that the cost ratio and the gain ratio separate completely on the
exact same family:

\textbf{Theorem 2 (Simultaneous cost--gain separation).} \emph{For every
\(k \ge 2\), every \(d \ge 50\), and every valid \(k\)-step exact greedy
trace \(T \in \mathcal{T}(G_{k,d}, k)\), we have
\(K(G_{k,d}) > O(G_{k,d}, k)\) and}
\[1 - \frac{d + 3}{2 d^2} \le \rho(G_{k,d}, k, T) \le 1.\]
\emph{Consequently, for every fixed \(k \ge 2\) and every integer
\(r \ge 1\), choosing \(d = \max(r(2k + 3) + 1, 50)\) yields an explicit
valid instance \((G_{k,d}, k)\) on which \textbf{every} valid greedy
trace \(T\) simultaneously satisfies}
\[\eta(G_{k,d}, k, T) < \frac{1}{r} \qquad \text{and} \qquad \rho(G_{k,d}, k, T) > 1 - \frac{1}{r}.\]

Every theorem in this subsection is formally verified in Lean 4 without
floating-point arithmetic or external axioms; verbatim formal
definitions and theorem statements appear in Appendix A.

\needspace{7\baselineskip}

\begin{center}\rule{0.5\linewidth}{0.5pt}\end{center}

\needspace{6\baselineskip}

\hypertarget{related-work-and-connection-to-greedy-k-median}{%
\subsection{\texorpdfstring{2. Related work and connection to greedy
\(k\)-median}{2. Related work and connection to greedy k-median}}\label{related-work-and-connection-to-greedy-k-median}}

\needspace{4\baselineskip}

\hypertarget{related-work}{%
\subsubsection{2.1 Related work}\label{related-work}}

\begin{enumerate}
\def\labelenumi{\arabic{enumi}.}
\tightlist
\item
  \textbf{NP-hardness and scalable greedy solvers.} Kooij and Achterberg
  (2023) established NP-hardness of computing \(O(G, k)\). Predari,
  Berner, Kooij, and Meyerhenke (2023) investigated global and local
  greedy edge-insertion algorithms for effective-resistance
  minimization. Zhou, Zehmakan, and Zhang (2025) proved
  non-supermodularity on \(P_4\) (\(k = 2\)), derived a graph-dependent
  submodularity-ratio bound for the gain ratio, and designed scalable
  approximate greedy algorithms, leaving worst-case guarantees for
  greedy open.
\item
  \textbf{Vanishing submodularity ratio vs actual greedy failure.}
  Achterberg and Kooij (2026, Theorems 8--10; preprint 2025) proved that
  the submodularity ratio \(\gamma\) vanishes as \(\gamma = O(1/N)\) on
  \(K_{2, N-2}\) augmented by two paths of length \(N/2\), causing the
  generic non-submodular greedy bound
  \((1/\alpha)(1 - e^{-\alpha \gamma})\) of Bian et al.~(2017) to
  collapse to \(0\). Collapsing a proof bound does not imply that greedy
  fails: their Table 3 reports \(\rho \in [0.976, 0.9997]\) on that
  family, and our exact rational evaluation for
  \(N \in \{6, 8, 10, 12\}\) and \(k \in \{2, 3\}\) confirms \(U > 1\)
  (greedy beats their reference set \(R\)). Their Section 6 leaves open
  whether any graph achieves \(\rho < 1 - 1/e \approx 0.6321\). Note a
  notation shift between versions: the arXiv preprint (Section 5) used
  \(\eta\) for the cost ratio, whereas the published journal article
  uses \(\eta\) for the gain ratio \(\rho\).
\item
  \textbf{Bi-criteria and convex-relaxation approaches.} Yalamanchili
  and Bhaskara (2026a) designed a clustering-based bi-criteria algorithm
  that achieves an \(O(k)\) cost-ratio approximation using \(2k\) edges
  (Theorem 1) and a \((4 + \delta)\)-approximation using
  \(O(k \log(k / \delta))\) edges (Theorem 2; the factor \(c\) is
  \(O(\log(k / \delta))\), that is, \(O(\log k)\) for fixed \(\delta\)),
  proved an \(\Omega(\sqrt{n/k})\) integrality gap for the
  Ghosh--Boyd--Saberi (2008) convex relaxation on cycles, and observed
  (Section 6, p.~3751) that no good worst-case analysis of greedy is
  known. In a follow-up preprint, Yalamanchili and Bhaskara (2026b,
  Theorem 5.1) reduce central-vertex selection to Frobenius-norm column
  subset selection on the Cholesky factor of \(L_{-s}^{-1}\), achieving
  \(K(G + F) \le 2(1 + 1/\epsilon)\,O(G, k) + n(n - 1)\) using at most
  \(2k(1 + \epsilon)\) simple edges (leaving purely multiplicative
  guarantees and exact-budget \(k\)-edge approximations open). Bhoite,
  Dhuli, Werner, and Kansanen (2026) studied budget-constrained weighted
  augmentation through convex/SDP relaxations and cost-aware greedy
  heuristics without proving worst-case lower bounds for greedy.
\item
  \textbf{Spanning-subgraph selection (TERM).} Li and Zhou (2025, 2026)
  studied selecting a spanning subgraph \(H \subseteq G\) with
  \(|E(H)| \le k\) in the regime \(k \ge n - 1\), a network-design
  problem distinct from adding a fixed budget \(k \ge 2\) of missing
  edges to an already-connected graph.
\item
  \textbf{Formalization context.} Mathlib provides basic simple-graph
  Laplacian definitions. Recent formalizations address simplicial
  Kirchhoff indices for Linial--Meshulam random complexes and
  network-topology matrices in Isabelle/HOL, but neither formalizes
  graph edge augmentation, exact greedy traces, or worst-case
  approximation ratios.
\end{enumerate}

\needspace{4\baselineskip}

\hypertarget{mechanism-and-comparison-with-greedy-k-median}{%
\subsubsection{\texorpdfstring{2.2 Mechanism and comparison with greedy
\(k\)-median}{2.2 Mechanism and comparison with greedy k-median}}\label{mechanism-and-comparison-with-greedy-k-median}}

Figure 1 shows the two augmentations that drive the construction. Greedy
first connects the clique to the sub-hub. The witness instead connects
the clique directly to each leg tip.

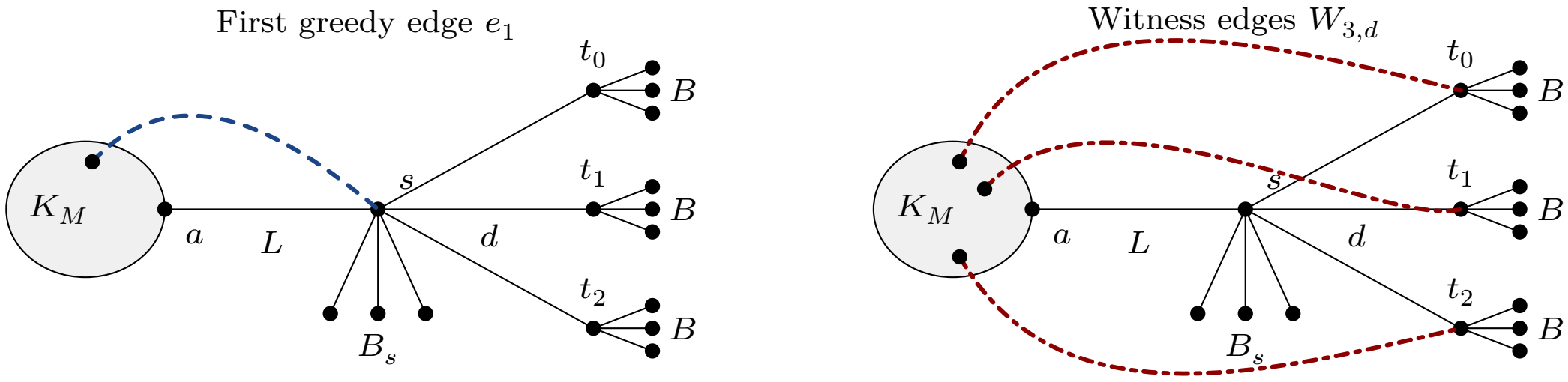
\begin{figure}[htbp]
\centering
\begin{tikzpicture}[
  font=\footnotesize,
  every path/.style={line cap=round},
  vertex/.style={circle,fill=black,inner sep=1.35pt},
  greedy/.style={accent,line width=1.1pt,dashed},
  witness/.style={red!55!black,line width=1.1pt,dash dot}
]
  \newcommand{\BroomBase}{
    \draw[fill=black!6] (0.82,0) ellipse [x radius=0.70,y radius=0.60];
    \coordinate (a) at (1.52,0);
    \coordinate (c0) at (0.88,0.42);
    \coordinate (c1) at (1.10,0.18);
    \coordinate (c2) at (0.88,-0.42);
    \coordinate (s) at (3.40,0);
    \draw (a) -- node[midway,below=2pt] {$L$} (s);
    \node at (0.58,0) {$K_M$};
    \node[vertex,label=below right:$a$] at (a) {};
    \foreach \i/\tipHeight in {0/1.05,1/0,2/-1.05} {
      \coordinate (t\i) at (5.30,\tipHeight);
      \draw (s) -- (t\i);
      \foreach \offset in {-0.20,0,0.20} {
        \draw (t\i) -- ++(0.52,\offset) node[vertex] {};
      }
      \node[vertex,label=above:$t_{\i}$] at (t\i) {};
      \node[right] at (5.84,\tipHeight) {$B$};
    }
    \node at (4.38,-0.23) {$d$};
    \foreach \offset in {-0.42,0,0.42} {
      \draw (s) -- ++(\offset,-0.92) node[vertex] {};
    }
    \node[below] at (3.40,-0.98) {$B_s$};
    \node[vertex,label=above right:$s$] at (s) {};
  }

  \BroomBase
  \draw[greedy] (c0) to[out=47,in=140,looseness=1.1] (s);
  \node[vertex] at (c0) {};
  \node at (3.30,1.63) {First greedy edge $e_1$};

  \begin{scope}[xshift=7.65cm]
    \BroomBase
    \draw[witness] (c0) to[out=66,in=166] (t0);
    \draw[witness] (c1) .. controls (2.05,1.27) and (4.60,-0.18) .. (t1);
    \draw[witness] (c2) to[out=-60,in=193] (t2);
    \foreach \i in {0,1,2} {\node[vertex] at (c\i) {};}
    \node at (3.30,1.63) {Witness edges $W_{3,d}$};
  \end{scope}
\end{tikzpicture}
\caption{The broom-clique graph at $k=3$, drawn without scale. The stem has
length $L$. Each leg has length $d$ and ends at a tip with $B$ leaves. The
sub-hub $s$ has $B_s$ leaves. The dashed edge shows the first greedy choice.
Dash-dotted edges show the witness.}
\end{figure}

Our construction has a transparent geometric interpretation in terms of
\textbf{greedy \(k\)-median}. In \(G_{k,d}\), a large clique \(K_M\)
(\(M \gg n - M\)) acts as an almost zero-resistance ``sink''
(\(R(u, v) \le 2/M\) inside \(K_M\)). For any set \(S\) of \(k\) edges
connecting \(K_M\) to tree vertices \(v_1, \dots, v_k\), the Kirchhoff
index is dominated by clique-to-tree pairs:
\[K(G_{k,d} + S) \approx M \sum_{x \notin K_M} R_{G_{k,d} + S}(x, K_M).\]
Adding an edge from \(K_M\) to a tree vertex \(v_i\) opens a
``facility'' at \(v_i\) whose effective resistance to \(K_M\) drops from
\(\mathrm{dist}_{\mathrm{tree}}(a, v_i)\) to \(\approx 1\), shortening
paths from nearby tree vertices to the sink. Under this lens, minimizing
\(K(G_{k,d} + S)\) mirrors \(k\)-median on the attached tree:

\begin{itemize}
\tightlist
\item
  The witness \(k\)-edge set \(W_{k,d}\) (feasible, but not claimed to
  be optimal) opens \(k\) facilities directly at the \(k\) leg tips
  \(t_0, \dots, t_{k-1}\), placing every tip leaf at resistance
  \(\approx 2\) from \(K_M\).
\item
  At Step 1, exact greedy opens a single facility at the tree's
  1-median---the sub-hub \(s\)---because a single edge from \(K_M\) to
  \(s\) simultaneously cuts the stem length \(L = 2 d^2\) off the
  distance to \textbf{all} \(k\) leg clusters at once.
\item
  Once \(e_1 = \{\mathrm{clique}(c_0), s\}\) is committed, the remaining
  \(k - 1\) edges cannot serve all \(k\) separated leg tips of length
  \(d\), leaving at least one cluster of \(B\) leaves at resistance
  \(\Omega(d)\) from \(K_M\).
\end{itemize}

Greedy fails in the same way on the classical \(k\)-median problem.
Bhattacharya, Eube, Röglin, and Schmidt (2020, Section 1, Figure 1) give
an instance for the deterministic heuristic that always adds the center
with the largest cost decrease: \(n\) points at \(a\), one point at
\(b\), and \(n\) points at \(c\), with
\(\mathrm{dist}(a, b) = \mathrm{dist}(b, c) = 1\). For \(k\)-means,
greedy picks \(b\) first and ends at cost \(\Omega(n)\), against an
optimum below \(1\). The same instance gives ratio \(n\) for metric
\(k\)-median at \(k = 2\): \(b\) is the unique best first center (cost
\(2n\), against \(2n + 1\) for every other point), every second center
leaves cost \(n\), and the optimum \(\{a, c\}\) costs \(1\). Dupré la
Tour and Saulpic (2026, Section 1) state the same \(\Omega(n)\) bound
for \(k\)-median and \(k\)-means. Our broom is a weighted analogue with
\(k\) clusters: \(s\) takes the role of \(b\), and the leg clusters take
the role of the clusters at \(a\) and \(c\). This connects directly to
Yalamanchili and Bhaskara (2026a), whose bi-criteria algorithm for
Kirchhoff-index augmentation reduces the problem to \(k\)-median
clustering with penalties.

Making this connection explicit clarifies both the intuition and what
requires genuine work beyond the metric \(k\)-median analogy:

\begin{enumerate}
\def\labelenumi{\arabic{enumi}.}
\tightlist
\item
  \textbf{Parallel paths and the \(k = 2\) degeneracy.} Adding edges
  creates parallel paths. The first-step marginal gain is governed by
  the quadratic Meyer ratio
  \(\Delta_G(e) = \frac{n \sum_x (\phi(x) - \bar\phi)^2}{1 + R_G(e)}\)
  instead of linear distance savings. In an unperturbed equal-leg broom
  (\(B_s = 0\)), the leading Step-1 gain comparison between \((c, s)\)
  and \((c, t_0)\) scales with \((k - 2) B L^2\) and \textbf{vanishes at
  \(k = 2\)}, where direct tip edges beat the sub-hub in the asymptotic
  clique-dominant limit. Attaching \(B_s = 2 d^5 \ll B = d^6\) pendant
  leaves to \(s\) breaks the \(k = 2\) degeneracy without spoiling the
  \(O(k M B)\) witness bound, unifying every fixed \(k \ge 2\).
\item
  \textbf{All-pool quantification and arbitrary continuations.} Unlike
  \(k\)-median where candidate facilities are discrete vertices, global
  edge augmentation allows arbitrary tree-to-tree and intra-leg
  shortcuts in \(C(G)\) at every step. Proving that Step 1 avoids every
  non-sub-hub edge in \(\binom{V}{2} \setminus E\) requires exact
  closed-form potentials over all six vertex classes, and proving the
  lower bound against arbitrary subsequent edges \(E_{\mathrm{rest}}\)
  (including tip-to-tip and leg-to-leg chords, yielding Corollary 1)
  uses a rank-nullity Dirichlet-energy argument rather than a metric
  covering bound.
\item
  \textbf{Exact simultaneous separation and machine-checked proof.} The
  same family yields an exact formal proof of \(\rho \to 1\) alongside
  \(\eta \to 0\) (Theorem 2), and every step---from rational Laplacian
  algebra to the final existential statements---is checked inside the
  Lean 4 kernel.
\end{enumerate}

\needspace{7\baselineskip}

\begin{center}\rule{0.5\linewidth}{0.5pt}\end{center}

\needspace{6\baselineskip}

\hypertarget{preliminaries-and-exact-rational-identities}{%
\subsection{3. Preliminaries and exact rational
identities}\label{preliminaries-and-exact-rational-identities}}

All identities below hold over \(\mathbb{Q}\) and are formalized without
floating-point arithmetic in the Lean 4 development.

For a connected graph \(G\) on \(V = \mathrm{Fin}\ n\) (\(n \ge 2\)) and
a root \(r \in V\), let \(L_{G, r}\) denote the
\((n - 1) \times (n - 1)\) principal submatrix of \(L_G\) obtained by
deleting row and column \(r\). Because \(G\) is connected, \(L_{G, r}\)
is symmetric positive definite and invertible over \(\mathbb{Q}\).

\textbf{Proposition 1 (Grounded semantic bridge).} \emph{For every
connected graph \(G\) on \(n \ge 2\) vertices and every root
\(r \in V\),}
\[K(G) = \frac{1}{2} \sum_{u, v \in V} R_G(u, v) = n \operatorname{tr}(L_{G, r}^{-1}) - \sum_{i, j \ne r} (L_{G, r}^{-1})_{ij},\]
\emph{where \(R_G(u, v) = \phi(u) - \phi(v)\) for any electrical
potential \(\phi : V \to \mathbb{Q}\) solving \(L_G \phi = e_u - e_v\).}

The vector \(e_u-e_v\) has sum zero. Therefore \(L_G^+(e_u-e_v)\) solves
the same potential equation as in Proposition 1. The two solutions
differ by a constant and give the same resistance.

\textbf{Proposition 2 (Exact Meyer rank-one gain; Meyer, 1973).}
\emph{Let \(e = \{u, v\} \in C(G)\) be a missing edge and let
\(\phi : V \to \mathbb{Q}\) satisfy \(L_G \phi = e_u - e_v\). Then
\(R_G(u, v) = \phi(u) - \phi(v) > 0\) and}
\[\Delta_G(e) := K(G) - K(G + e) = \frac{n \sum_{x \in V} \phi(x)^2 - \bigl(\sum_{x \in V} \phi(x)\bigr)^2}{1 + R_G(u, v)} = \frac{n \sum_{x \in V} (\phi(x) - \bar\phi)^2}{1 + R_G(u, v)},\]
\emph{where \(\bar\phi = \frac{1}{n} \sum_{x \in V} \phi(x)\).}

\textbf{Proposition 3 (Laplacian Cauchy--Schwarz).} \emph{For any
connected graph \(G\), any \(u, v \in V\), and any test vector
\(f : V \to \mathbb{Q}\) with Dirichlet energy
\(\mathcal{E}_G(f) = f^\top L_G f = \sum_{\{x, y\} \in E} (f(x) - f(y))^2\),}
\[(f(u) - f(v))^2 \le R_G(u, v) \cdot \mathcal{E}_G(f).\]

\textbf{Proposition 4 (Resistance bounds, edge monotonicity, and
harmonic maximum principle).} \emph{In any connected graph \(G\):}

\begin{enumerate}
\def\labelenumi{\arabic{enumi}.}
\tightlist
\item
  \emph{(Triangle inequality and walk bound.)}
  \(R_G(u, w) \le R_G(u, v) + R_G(v, w)\) and
  \(R_G(u, v) \le \mathrm{dist}_G(u, v)\).
\item
  \emph{(Rayleigh monotonicity.)} If \(H\) is a spanning supergraph of
  \(G\) (\(E(G) \subseteq E(H)\)), then \(R_H(u, v) \le R_G(u, v)\) for
  all \(u, v \in V\), and hence \(K(H) \le K(G)\). In particular, for
  any trace \(T = (e_1, \dots, e_k)\), \(Q(T) \le K(G + e_1)\).
\item
  \emph{(Embedded clique bound.)} If \(u, v\) belong to a clique
  \(K_M \subseteq G\), then \(R_G(u, v) \le 2 / M\) (proved directly
  from Proposition 3 and Dirichlet energy).
\item
  \emph{(Harmonic maximum/minimum principle.)} If
  \(L_G \phi = e_u - e_v\), then \(\phi(v) \le \phi(x) \le \phi(u)\) for
  every \(x \in V\).
\end{enumerate}

\needspace{7\baselineskip}

\begin{center}\rule{0.5\linewidth}{0.5pt}\end{center}

\needspace{6\baselineskip}

\hypertarget{finite-baselines-and-structural-discovery}{%
\subsection{4. Finite baselines and structural
discovery}\label{finite-baselines-and-structural-discovery}}

Before constructing the asymptotic family, exact rational computation
established two finite reference layers and uncovered the broom-clique
obstruction:

\begin{enumerate}
\def\labelenumi{\arabic{enumi}.}
\tightlist
\item
  \textbf{Exhaustive \(2 \le n \le 7\) exact baseline.} Using the same
  frozen exact rational evaluator employed for our small broom checks
  (implemented over \(\mathbb{Q}\) and included in the artifact package;
  see Appendix C), we evaluated all 995 connected non-isomorphic graphs
  on \(2 \le n \le 7\) vertices (5,154 instances covering all feasible
  budgets for \(n \le 6\) and \(k \in \{2, \dots, 6\}\) for \(n = 7\);
  1,286,772 feasible subsets enumerated). Exact greedy is optimal for
  every graph with \(n \le 4\) and first becomes suboptimal on \(P_5\)
  at \(k = 2\) (\(\eta = 253/270\), \(\rho = 390/407\), independently
  checked in our Lean 4 kernel). Across all \(n \le 7\), the exact
  minimum cost ratio is \(\eta = 608/651 \approx 0.933948\)
  (\(n = 7, k = 2\), NetworkX atlas ID 286) and the exact minimum gain
  ratio is \(\rho = 110/123 \approx 0.894309\) (\(n = 6, k = 2\), atlas
  ID 188), identical across best-tie and worst-tie quantifiers. A
  separate vector-stream audit of the 9-vertex example in Figure 4a of
  Achterberg and Kooij (2026) is recorded in Appendix B.
\item
  \textbf{Discovery of the hub--sub-hub--leg mechanism (\(n \le 40\)).}
  Budgeted graph search with exact rational verification produced 230
  certified suboptimal instances on \(n \le 40\), reaching the smallest
  \(U = 1397481684/1825536929 \approx 0.765518\) and the smallest
  \(\rho_W \approx 0.861199\), both at \(n = 40, k = 3\) but in two
  different graphs. The archive also contains a \(22\)-vertex, \(k = 3\)
  witness with \(U = 4723390679/5743386324 < 439/500\), certified purely
  by Lean 4 kernel reduction. Every extremal graph converged to the same
  skeleton: a dense hub joined by a long stem to a sub-hub from which
  \(k\) legs branch out.
\item
  \textbf{Resolving the \(k = 2\) obstruction.} Attaching
  \(B_s = 2 d^5\) pendant leaves directly to the sub-hub \(s\) unifies
  every fixed budget \(k \ge 2\) into a single construction. The reason
  is visible in the Step-1 margin of Section 5.4: its leading term
  \((k - 2) B L^2\) vanishes at \(k = 2\), and the term \(B_s L^2\)
  replaces it. \emph{Remark.} For \(B_s = 0\), the same margin stays
  positive for every \(k \ge 3\), and the \(B_s = 0\) rows of the
  instance table in Section 6.2 give small cost ratios at \(k = 3\). We
  state and verify Theorems 1--2 only for \(B_s = 2 d^5\). A proof for
  \(B_s = 0\) and \(k \ge 3\) needs the error-term accounting of Section
  5.4 in that case; we do not include it.
\end{enumerate}

\needspace{7\baselineskip}

\begin{center}\rule{0.5\linewidth}{0.5pt}\end{center}

\needspace{6\baselineskip}

\hypertarget{proofs-of-theorems-12-and-corollary-1}{%
\subsection{5. Proofs of Theorems 1--2 and Corollary
1}\label{proofs-of-theorems-12-and-corollary-1}}

\needspace{4\baselineskip}

\hypertarget{the-sub-hub-leaf-broom-clique-graph-g_kd}{%
\subsubsection{\texorpdfstring{5.1 The sub-hub-leaf broom-clique graph
\(G_{k,d}\)}{5.1 The sub-hub-leaf broom-clique graph G\_\{k,d\}}}\label{the-sub-hub-leaf-broom-clique-graph-g_kd}}

Figure 1 illustrates the construction at \(k=3\). For general integers
\(k \ge 2\) and \(d \ge 50\), set
\[L = 2 d^2, \qquad B = d^6, \qquad B_s = 2 d^5, \qquad M = k d^{10}, \qquad n = M + L + B_s + k d + k B.\]
Construct \(G_{k,d}\) from the following vertex classes:

\begin{enumerate}
\def\labelenumi{\arabic{enumi}.}
\tightlist
\item
  A single \texttt{anchor} vertex \(a\) and \(M - 1\) clique twins
  \texttt{clique\ c} (\(c \in \{0, \dots, M - 2\}\)), together inducing
  a complete graph \(K_M\).
\item
  A stem path \(\mathrm{stem}(0), \dots, \mathrm{stem}(L - 1)\) of \(L\)
  vertices, with the explicit edge \(\{a, \mathrm{stem}(0)\}\) and
  consecutive edges \(\{\mathrm{stem}(i), \mathrm{stem}(i + 1)\}\) for
  \(0 \le i \le L - 2\). Thus \(\mathrm{dist}_{G_{k,d}}(a, s) = L\),
  where the sub-hub is \(s = \mathrm{stem}(L - 1)\).
\item
  \(B_s\) pendant sub-hub leaves \texttt{sleaf\ q}
  (\(q \in \{0, \dots, B_s - 1\}\)), each adjacent solely to \(s\).
\item
  \(k\) vertex-disjoint leg paths
  \(\mathrm{leg}(j, 0), \dots, \mathrm{leg}(j, d - 1)\)
  (\(j \in \{0, \dots, k - 1\}\)), with
  \(\{s, \mathrm{leg}(j, 0)\} \in E\) and consecutive edges
  \(\{\mathrm{leg}(j, r), \mathrm{leg}(j, r + 1)\}\). The \(j\)-th tip
  is \(t_j = \mathrm{leg}(j, d - 1)\), at distance \(d\) from \(s\).
\item
  \(B\) pendant tip leaves \texttt{leaf\ j\ q}
  (\(q \in \{0, \dots, B - 1\}\)), each adjacent solely to \(t_j\).
\end{enumerate}

Because \(k < M - 1\), the \(k\)-edge witness set
\[W_{k,d} = \bigl\{\{\mathrm{clique}(j),\ t_j\} : j \in \{0, \dots, k - 1\}\bigr\}\]
consists of \(k\) distinct missing edges of \(G_{k,d}\).

Because \(G_{k,d}\) is a tree attached to \(K_M\) at the cut-vertex
\(a\), the anchor-grounded Green's function
\(\psi_w : V \to \mathbb{Q}\) solving \(L_{G_{k,d}} \psi_w = e_w - e_a\)
with \(\psi_w(a) = 0\) has an exact piecewise-linear closed form:

\begin{itemize}
\tightlist
\item
  \(\psi_a \equiv 0\).
\item
  For \(w = \mathrm{clique}(c)\): \(\psi_w(\mathrm{clique}(c)) = 2/M\),
  \(\psi_w(\mathrm{clique}(c')) = 1/M\) for \(c' \ne c\), and
  \(\psi_w = 0\) outside the clique twins.
\item
  For \(w\) in the tree component (stem, sub-hub leaves, legs, tip
  leaves): \(\psi_w(x)\) equals the length of the shared prefix from
  \(a\) to \(w\) and \(x\) in the tree component, and \(0\) on \(K_M\).
\end{itemize}

By linearity, \(\phi_{u, v} = \psi_u - \psi_v\) satisfies
\(L_{G_{k,d}} \phi_{u, v} = e_u - e_v\) for every pair \((u, v)\),
giving the exact effective resistance
\(R_{G_{k,d}}(u, v) = \psi_u(u) + \psi_v(v) - \psi_u(v) - \psi_v(u)\).
Inside the tree component \(R_{G_{k,d}}(u, v)\) equals the tree
distance, and between any clique twin \(\mathrm{clique}(c)\) and any
tree vertex \(v\),
\(R_{G_{k,d}}(\mathrm{clique}(c), v) = \mathrm{dist}_{\mathrm{tree}}(a, v) + 2/M\).

\needspace{4\baselineskip}

\hypertarget{upper-bound-on-the-witness-cost-kg_kd-w_kd}{%
\subsubsection{\texorpdfstring{5.2 Upper bound on the witness cost
\(K(G_{k,d} + W_{k,d})\)}{5.2 Upper bound on the witness cost K(G\_\{k,d\} + W\_\{k,d\})}}\label{upper-bound-on-the-witness-cost-kg_kd-w_kd}}

In \(H = G_{k,d} + W_{k,d}\), every vertex \(u \in V\) has a partner
\(p(u) \in K_M\) joined to \(u\) by an explicit short walk of length
\(\delta(u)\):

\begin{itemize}
\tightlist
\item
  \(u \in K_M\): \(p(u) = u\), \(\delta(u) = 0\).
\item
  \(u = \mathrm{stem}(i)\): \(p(u) = a\), \(\delta(u) = i + 1 \le L\).
\item
  \(u = \mathrm{sleaf}(q)\): walk
  \(u \to s \to t_0 \to \mathrm{clique}(0)\), so \(\delta(u) = d + 2\).
\item
  \(u = \mathrm{leg}(j, r)\): walk \(u \to t_j \to \mathrm{clique}(j)\),
  so \(\delta(u) = d - r \le d\).
\item
  \(u = \mathrm{leaf}(j, q)\): walk
  \(u \to t_j \to \mathrm{clique}(j)\), so \(\delta(u) = 2\).
\end{itemize}

By Proposition 4 (triangle inequality, walk bound, and embedded clique
bound \(R_H(p(u), p(v)) \le 2/M\)),
\[R_H(u, v) \le \delta(u) + \delta(v) + \frac{2}{M}.\] Summing over all
ordered pairs \((u, v) \in V \times V\) and dividing by \(2\) yields the
elementary walk bound
\[K(G_{k,d} + W_{k,d}) \le n S + \frac{n^2}{M}, \qquad S := L^2 + B_s(d + 2) + k d^2 + 2 k B.\]

The walk bound alone does not give \((2k + 3) M B\) for all \(k\).
Because \(n - M \ge k B\), its cross-terms \(M \cdot k d^2 = k^2 B^2\)
and \((n - M) \cdot 2 k B \ge 2 k^2 B^2\) contribute at least
\(3 k^2 B^2 = (3k / d^4) M B\). Together with the terms
\(M (L^2 + B_s (d + 2)) \ge 2 M B\) and \(n^2 / M \ge M\), this exceeds
\((2k + 3) M B\) whenever \(k > d^4 / 3\). We therefore sharpen the walk
bound with the parallel law.

\textbf{Proposition 5 (Parallel law).} \emph{Let \(G\) be a connected
graph and let \(e = \{u, v\}\) be a missing edge of \(G\). Then}
\[R_{G + e}(u, v) = \frac{R_G(u, v)}{1 + R_G(u, v)},\] \emph{and
\(x \mapsto x / (1 + x)\) is increasing on \([0, \infty)\).}

\emph{Proof.} Let \(L_G \phi = e_u - e_v\), so that
\(R_G(u, v) = \phi(u) - \phi(v)\) by Proposition 1. Since
\(L_{G + e} = L_G + (e_u - e_v)(e_u - e_v)^\top\),
\[L_{G + e} \phi = (e_u - e_v) + (\phi(u) - \phi(v))(e_u - e_v) = (1 + R_G(u, v))(e_u - e_v),\]
so \((1 + R_G(u, v))^{-1} \phi\) is a potential for \(G + e\) between
\(u\) and \(v\), and Proposition 1 gives
\(R_{G + e}(u, v) = R_G(u, v) / (1 + R_G(u, v))\). \(\square\)

Now fix \(j\) and write \(e_j = \{\mathrm{clique}(j), t_j\}\) and
\(H_j = G_{k,d} + (W_{k,d} \setminus \{e_j\})\). In \(H_j\), the walk
\(\mathrm{clique}(j) \to a \to \mathrm{stem}(0) \to \cdots \to s \to \mathrm{leg}(j, 0) \to \cdots \to t_j\)
has \(L + d + 1\) edges: one clique edge, a stem walk of \(L\) edges
from \(a\), and a leg walk of \(d\) edges from \(s\). Proposition 4
bounds the clique edge by \(2 / M \le 1\) and each walk by its length,
so
\[\rho_j := R_{H_j}(\mathrm{clique}(j), t_j) \le L + d + \frac{2}{M} \le L + d + 1,\]
and Proposition 5 yields
\[R_H(\mathrm{clique}(j), t_j) = \frac{\rho_j}{1 + \rho_j} \le 1 - \frac{1}{L + d + 2}.\]
For \(x \in K_M\) and every tip leaf \(\mathrm{leaf}(j, q)\), the
triangle inequality therefore improves the walk bound by exactly the
parallel-law gain:
\[R_H(x, \mathrm{leaf}(j, q)) \le \frac{2}{M} + \Bigl(1 - \frac{1}{L + d + 2}\Bigr) + 1 = \delta(x) + \delta(\mathrm{leaf}(j, q)) + \frac{2}{M} - \frac{1}{L + d + 2}.\]
The gain \(1 / (L + d + 2)\) applies to the \(2 M k B\) ordered pairs
with one vertex in \(K_M\) and the other a tip leaf. Summing as before
gives the refined bound
\[K(G_{k,d} + W_{k,d}) \le n S + \frac{n^2}{M} - \frac{M k B}{L + d + 2}. \tag{1a}\]

It remains to bound the right-hand side of (1a) for \(k \ge 2\) and
\(d \ge 50\). Put \(R_0 := L^2 + B_s(d + 2) = 4 d^4 + 2 d^6 + 4 d^5\),
so that \(S = R_0 + k d^2 + 2 k B\). For \(d \ge 50\),
\[R_0 \le 2.2 B, \qquad n - M = L + B_s + k d + k B \le 2 k B, \qquad L + d + 2 \le 4 d^2.\]
With \(M = k d^{10}\) and \(B = d^6\),
\[M S \le 2.2 M B + 2 k M B + k^2 B^2, \qquad (n - M) S \le 4.4 k B^2 + 2 k^2 d^2 B + 4 k^2 B^2,\]
\[\frac{n^2}{M} \le M + 4 k B + 4 k d^2.\] The parallel-law gain pays
for the three quadratic cross terms exactly:
\[\frac{M k B}{L + d + 2} \ge \frac{M k B}{4 d^2} = \frac{k^2 d^{14}}{4} \ge 5 k^2 B^2 + 2 k^2 d^2 B,\]
where the last step is \(d^6 \ge 20 d^4 + 8\), which holds for
\(d \ge 50\). Hence
\[K(G_{k,d} + W_{k,d}) \le (2k + 2.2) M B + 4.4 k B^2 + 4 k B + M + 4 k d^2.\]
Each of the four lower-order terms is at most \(0.2 M B\), because
\(22 \le d^4\), \(20 \le d^{10}\), \(5 \le d^6\), and \(20 \le d^{14}\)
for \(d \ge 50\). Therefore
\[K(G_{k,d} + W_{k,d}) \le (2k + 3) M B \tag{1b}\] for every \(k \ge 2\)
and \(d \ge 50\), with no restriction on \(k\) relative to \(d\).

\needspace{4\baselineskip}

\hypertarget{universal-lower-bound-after-a-sub-hub-first-step}{%
\subsubsection{5.3 Universal lower bound after a sub-hub first
step}\label{universal-lower-bound-after-a-sub-hub-first-step}}

Suppose Step 1 adds any edge \(e_1 = \{\mathrm{clique}(c_0), s\}\), and
let \(E_{\mathrm{rest}}\) be \textbf{any} list of \(k - 1\) additional
edges (greedy, optimal, or adversarial). Set
\(H' = G_{k,d} + e_1 + E_{\mathrm{rest}}\).

For any vector \(w = (w_0, \dots, w_{k-1}) \in \mathbb{Q}^k\), define a
leg-linear test potential \(f_w : V \to \mathbb{Q}\) by:

\begin{itemize}
\tightlist
\item
  \(f_w(u) = 0\) on \(K_M\), the stem, and all sub-hub leaves;
\item
  \(f_w(\mathrm{leg}(j, r)) = \frac{r + 1}{d} w_j\) along leg \(j\);
\item
  \(f_w(\mathrm{leaf}(j, q)) = w_j\) on every leaf attached to tip
  \(t_j\).
\end{itemize}

Every edge of \(G_{k,d}\) has squared voltage drop \(0\) except the
\(d\) edges of each leg \(j\), each carrying drop \(w_j / d\). Moreover
\(f_w(\mathrm{clique}(c_0)) = f_w(s) = 0\), so \(e_1\) has zero drop.
Consider the \(\mathbb{Q}\)-linear map
\[\Phi : \mathbb{Q}^k \to \mathbb{Q}^{k-1}, \qquad w \mapsto \bigl(f_w(u_i) - f_w(v_i)\bigr)_{i=1}^{k-1}\]
evaluating the voltage drop across the \(k - 1\) edges of
\(E_{\mathrm{rest}}\). Because
\(\dim_{\mathbb{Q}}(\mathbb{Q}^k) = k > k - 1 = \dim_{\mathbb{Q}}(\mathbb{Q}^{k-1})\),
rank-nullity guarantees a nonzero vector \(w \in \ker \Phi\).

For this nonzero \(w\), every added edge in
\(\{e_1\} \cup E_{\mathrm{rest}}\) carries zero drop, so
\[\mathcal{E}_{H'}(f_w) = \mathcal{E}_{G_{k,d}}(f_w) = \frac{1}{d} \sum_{j=0}^{k-1} w_j^2 > 0.\]
Applying Proposition 3 to every pair
\((x, \mathrm{leaf}(j, q)) \in K_M \times \{\mathrm{leaf}(j, q)\}\)
gives
\(w_j^2 \le R_{H'}(x, \mathrm{leaf}(j, q)) \cdot \mathcal{E}_{H'}(f_w)\).
Summing over all \(M\) vertices of \(K_M\), all \(k\) legs, and all
\(B\) leaves per leg yields
\[K(H') \ge \sum_{x \in K_M} \sum_{j=0}^{k-1} \sum_{q=0}^{B-1} R_{H'}(x, \mathrm{leaf}(j, q)) \ge \frac{M B \sum_{j=0}^{k-1} w_j^2}{\frac{1}{d} \sum_{j=0}^{k-1} w_j^2} = M B d. \tag{2}\]

\needspace{4\baselineskip}

\hypertarget{trapping-step-1-on-the-sub-hub-orbit}{%
\subsubsection{5.4 Trapping Step 1 on the sub-hub
orbit}\label{trapping-step-1-on-the-sub-hub-orbit}}

We show that on \(G_{k,d}\) (\(k \ge 2\), \(d \ge 50\)), every missing
edge
\(e \notin \{\{\mathrm{clique}(c), s\} : c \in \{0, \dots, M - 2\}\}\)
has strictly smaller Step-1 marginal gain than
\(e^* = \{\mathrm{clique}(c_0), s\}\), routing the comparison through
the anchor--sub-hub edge \(e_a = \{a, s\}\).

\textbf{Step A (\(\Delta(e_a) < \Delta(e^*)\)).} Write
\(N_{\mathrm{tr}}=n-M\) and \(S_s=\sum_x\psi_s(x)>0\). The supports of
\(\psi_s\) and \(\psi_{\mathrm{clique}(c_0)}\) are disjoint. The latter
potential has sum \(1\) and sum of squares \((M+2)/M^2\). Thus switching
from \(\psi_s\) to \(\psi_s-\psi_{\mathrm{clique}(c_0)}\) adds
\(n(M+2)/M^2+2S_s-1>2S_s\) to the numerator of Proposition 2 and adds
\(2/M\) to its denominator. The old numerator is at most \(nLS_s\) since
\(0\le\psi_s\le L\). Now \(N_{\mathrm{tr}}L\le 4kd^8<M\), so
\(nL<M(1+L)\). Cross-multiplication gives the strict gain comparison.

\textbf{Step B (\(\Delta(e) < \Delta(e_a)\) for all other missing edges
\(e\)).} For \(e_a = \{a, s\}\), the potential \(\psi_s\) equals \(0\)
on \(K_M\) and \(L\) on all \(B_s + k B\) pendant leaves, with
\(R(e_a) = L\). Applying Cauchy--Schwarz on \(V \setminus K_M\) inside
Proposition 2 and dropping nonnegative non-leaf terms yields
\[\Delta(e_a) \ge M \cdot \frac{(B_s + k B) L^2}{1 + L}. \tag{3}\]

Now take any missing edge
\(e = \{u, v\} \notin \{e_a\} \cup \{\{\mathrm{clique}(c), s\}\}\) with
anchor-grounded potential \(\phi = \phi_{u, v}\) (\(\phi(a) = 0\)) and
resistance \(R = R(e)\). Dropping the nonpositive term
\(-\bigl(\sum_x \phi(x)\bigr)^2\) in Proposition 2 gives
\(\Delta(e) \le \frac{n}{1 + R} \sum_{x \in V} \phi(x)^2\). Decomposing
\(\sum_{x \in V} \phi(x)^2\) across \(K_M\), the pendant clusters, and
the remaining \(L + k d\) internal stem/leg vertices plus at most two
endpoint overrides gives:

\begin{itemize}
\tightlist
\item
  \emph{Clique contribution:} Every vertex of \(K_M\) has
  \(|\phi(x)| \le 2/M\), so \(\sum_{x \in K_M} \phi(x)^2 \le 1\),
  contributing at most \(n / (1 + R) \le n\).
\item
  \emph{Internal stem/leg and endpoint-override contribution:} By
  Proposition 4 (harmonic maximum principle), \(|\phi(x)| \le R\), so
  the \(L + k d\) internal vertices and at most two pendant endpoints
  contribute at most
  \(n(L + k d + 2) \frac{R^2}{1 + R} \le n(L + k d + 2) R\).
\item
  \emph{Dominant cluster ratio:} Every non-endpoint vertex in a pendant
  cluster shares the potential of \(s\) or \(t_j\). Letting
  \(p = |\mathrm{stemCoord}(u) - \mathrm{stemCoord}(v)| \in [0, L]\) be
  the stem span of \(e\) and using the tree-distance lower bound on
  \(R(e)\), a three-case analysis on \(p\) proves that for every
  \(e \notin \{e_a, \{\mathrm{clique}(c), s\}\}\),
  \[\frac{B_s \phi(s)^2 + \sum_{j=0}^{k-1} B \phi(t_j)^2}{1 + R(e)} \le \frac{(B_s + (k - 1) B) L^2 + B(L + 1)^2}{L + 2}. \tag{4}\]
\end{itemize}

Write \(C=B_s+kB\) and call the right side of (4) \(F\). For a vertex
\(w\), let \(b(w)\) be the length of the initial stem segment on the
path from \(a\) to \(w\), and let \(b_j(w)\) be its depth along leg
\(j\), capped at the tip and zero off that leg and its leaves. Put
\(q_j=|b_j(u)-b_j(v)|\). The closed forms of Section 5.1 give
\(|\phi(s)|=p\), \(|\phi(t_j)|\le p+q_j\), and \(R\ge p+\sum_j q_j\).
The latter inequality counts the stem and leg segments on the tree path,
ignoring pendant and clique contributions.

\begin{enumerate}
\def\labelenumi{\arabic{enumi}.}
\tightlist
\item
  If \(p=0\), the numerator in (4) is at most \(B\sum_j q_j^2\le BdR\).
  The ratio is at most \(Bd\le B(L+1)^2/(L+2)\le F\).
\item
  If \(1\le p<L\), at least one endpoint has stem coordinate below
  \(L\), so at most one \(q_j\) is nonzero. When all are zero, the ratio
  is at most \(C(L-1)^2/L\), since \(p^2/(1+p)\) is increasing.
  Subtracting this bound from \(F\) and multiplying by \(L(L+2)\) gives
  \(C(3L-2)+BL(2L+1)>0\).
\item
  If \(p=L\), one endpoint is in the clique and at most one \(q_j\) is
  nonzero. When all are zero, the other endpoint must be a sub-hub leaf
  because the two sub-hub edge types were excluded. Thus \(R\ge L+1\)
  and the ratio is at most \(CL^2/(L+2)\le F\).
\end{enumerate}

In the last two cases with one positive \(q=q_j\), the ratio is at most
\[f(p,q)=\frac{(C-B)p^2+B(p+q)^2}{1+p+q}.\] Both terms increase with
\(p\) for fixed \(q\), so it suffices to bound \(f(L,q)\). For
\(1\le q\le d\),
\[(L+2)(L+q+1)[f(L,1)-f(L,q)]=(q-1)[(C-B)L^2+B-B(L+2)(L+q+1)]\ge0.\]
Indeed \(C-B\ge B(1+2/d)\) and
\(L^2(1+2/d)+1-(L+2)(L+d+1)=6d^3-6d^2-2d-1>0\). This proves (4).

Subtract \(F\) from the right side of (3) divided by \(M\). The
difference is
\[\frac{B_s L^2+(k-2)BL^2-B(3L+1)}{(L+1)(L+2)}\ge \frac{3}{5}kd^5.\] The
numerator is at least \([4(k-2)d+7]d^9\ge 3kd^9\), and the denominator
is at most \(5d^4\). The term \(B_sL^2\) supplies the margin at \(k=2\).
For the error terms, \(R\le 2(L+d+1)\) by the walk bound. Put
\(E=1+(L+kd+2)2(L+d+1)\). Then \(E\le 13kd^4\), \(F\le CL+2B\le3kd^8\),
and \(n\le 3M/2\). Consequently
\[(n-M)F+nE\le 26 k^2 d^{14}<\frac{3}{5}k^2 d^{15}.\] Here
\(n-M\le 2kB\) by Section 5.2, and the strict comparison holds for
\(d\ge50\). Thus \(n(F+E)<MCL^2/(L+1)\), proving
\(\Delta(e)<\Delta(e_a)<\Delta(e^*)\).

\needspace{4\baselineskip}

\hypertarget{completion-of-theorem-1-and-corollary-1}{%
\subsubsection{5.5 Completion of Theorem 1 and Corollary
1}\label{completion-of-theorem-1-and-corollary-1}}

Because \(G_{k,d}\) is finite and \(|C(G_{k,d})| \ge k\), at least one
valid \(k\)-step greedy trace exists. By Section 5.4, every valid first
greedy edge has the form \(e_1 = \{\mathrm{clique}(c_0), s\}\).
Combining (1b) with (2) directly yields Corollary 1: for any
\((k - 1)\)-edge continuation \(E_{\mathrm{rest}}\) and any \(k \ge 2\),
\(d \ge 50\),
\[d \cdot K(G_{k,d} + W_{k,d}) \le (2k + 3) M B d \le (2k + 3) \cdot K(G_{k,d} + e_1 + E_{\mathrm{rest}}).\]
Specializing to any valid \(k\)-step greedy trace \(T\) proves Theorem
1. Since
\(n = k d^{10} + 2 d^2 + 2 d^5 + k d + k d^6 = (1 + O(d^{-4})) k d^{10}\),
we have \(d = \Theta((n/k)^{1/10})\), so Theorem 1 gives the explicit
rate
\[\eta_{\mathrm{best}}(G_{k,d}, k) \le \frac{2k + 3}{d} = O\!\left(k^{11/10} n^{-1/10}\right).\]
At the smallest proof-valid parameter \((k = 2, d = 50)\), the formal
family has \(n \approx 2 \times 10^{17}\) vertices; concrete mid-sized
instances with \(n \in [1{,}180, 8{,}560]\) and exact \(U < 1/2\) are
verified in Section 6.2. \(\square\)

\needspace{4\baselineskip}

\hypertarget{proof-of-theorem-2-simultaneous-rho-to-1}{%
\subsubsection{\texorpdfstring{5.6 Proof of Theorem 2 (simultaneous
\(\rho \to 1\))}{5.6 Proof of Theorem 2 (simultaneous \textbackslash rho \textbackslash to 1)}}\label{proof-of-theorem-2-simultaneous-rho-to-1}}

Fix \(k \ge 2\), \(d \ge 50\), and any valid \(k\)-step greedy trace
\(T = (e_1, \dots, e_k)\) on \(G_{k,d}\).

\begin{enumerate}
\def\labelenumi{\arabic{enumi}.}
\tightlist
\item
  \textbf{Lower bound on initial Kirchhoff index \(K(G_{k,d})\).} For
  every \(x \in K_M\), \(j \in \{0, \dots, k - 1\}\), and
  \(q \in \{0, \dots, B - 1\}\), the exact potential formula gives
  \(R_{G_{k,d}}(x, \mathrm{leaf}(j, q)) \ge L + d + 1 > 2 d^2\). Summing
  over the \(k M B\) clique--tip-leaf pairs alone yields
  \[K(G_{k,d}) \ge 2 k M B d^2. \tag{5}\]
\item
  \textbf{Upper bound on \(Q(T)\) via Step 1.} By Section 5.4,
  \(e_1 = \{\mathrm{clique}(c_0), s\}\) for some \(c_0\). By Proposition
  4 (Rayleigh monotonicity), \(Q(T) \le K(G_{k,d} + e_1)\). In
  \(G_{k,d} + e_1\), every vertex \(u \in V\) has a short walk to
  \(K_M\) of length \(\delta_1(u)\): \(0\) on \(K_M\), at most \(L\) on
  the stem, \(2\) on every sub-hub leaf
  (\(u \to s \to \mathrm{clique}(c_0)\)), at most \(d + 1\) on every leg
  vertex, and \(d + 2\) on every tip leaf
  (\(u \to t_j \to s \to \mathrm{clique}(c_0)\)). Applying the same
  walk-plus-clique bound as in Section 5.2 yields
  \[K(G_{k,d} + e_1) \le n \bigl(L^2 + 2 B_s + k d (d + 1) + k B (d + 2)\bigr) + \frac{n^2}{M} \le (d + 3) k M B \tag{6}\]
  To see the last estimate, \(n\le M+2kB\) gives \(n/M\le 1+2/d^4\) and
  \(n^2/M\le 4M\le kMB/10\). Also,
  \[L^2+2B_s+kd(d+1)\le 5d^5+2kd^2\le kB/5.\] Dividing by \(kMB\), the
  bound is at most \((1+2/d^4)(d+11/5)+1/10\le d+3\) for \(d\ge50\).
\item
  \textbf{Combining (5) and (6).} Because
  \(0 < O(G_{k,d}, k) \le Q(T) \le (d + 3) k M B < 2 d^2 k M B \le K(G_{k,d})\)
  (since \(d + 3 < 2 d^2\) for \(d \ge 50\)), we have
  \(K(G_{k,d}) - O(G_{k,d}, k) > 0\) and
  \[\rho(G_{k,d}, k, T) = \frac{K(G_{k,d}) - Q(T)}{K(G_{k,d}) - O(G_{k,d}, k)} \ge \frac{K(G_{k,d}) - Q(T)}{K(G_{k,d})} = 1 - \frac{Q(T)}{K(G_{k,d})} \ge 1 - \frac{d + 3}{2 d^2}.\]
  Finally, for any integer \(r \ge 1\), setting
  \(d = \max(r(2k + 3) + 1, 50)\) guarantees \(r(2k + 3) < d\) (so
  \(\eta(G_{k,d}, k, T) < 1/r\) by Theorem 1), and \(r(d + 3) < 2 d^2\)
  since \(d > 7 r\) and \(d \ge 50\) (so
  \(\rho(G_{k,d}, k, T) > 1 - 1/r\)). \(\square\)
\end{enumerate}

\needspace{4\baselineskip}

\hypertarget{a-lower-bound-for-every-augmentation-of-g_kd}{%
\subsubsection{\texorpdfstring{5.7 A lower bound for every augmentation
of
\(G_{k,d}\)}{5.7 A lower bound for every augmentation of G\_\{k,d\}}}\label{a-lower-bound-for-every-augmentation-of-g_kd}}

Call \(K_M\), the stem, and the sub-hub leaves the \emph{core} of
\(G_{k,d}\). The bound (2) needs an added edge with both endpoints in
the core. The next proposition needs no such edge: it holds for every
set of \(k\) missing edges. The stem length \(L\) and the number \(B_s\)
do not enter.

\textbf{Proposition 6 (Tip-leaf bound).} \emph{Let \(G\) have the
structure of Section 5.1 for parameters \(M\ge2\), \(k\ge 1\),
\(d\ge1\), \(L\ge1\), \(B\ge1\), and \(B_s\ge0\). For every set \(S\) of
\(k\) missing edges of \(G\),}
\[K(G+S)\ge M\left[kB\left(1+\frac{1}{2+1/d}\right)-2k\right]. \tag{6a}\]

\emph{Proof.} For leg \(j\), assign potential zero outside that leg and
its tip leaves. Increase it in steps of \(1/d\) from the sub-hub to
\(1\) at the tip, then give every leaf on that leg potential \(1\). Let
\(m_j\) count the edges of \(S\) that touch the leg or its tip leaves.
The energy of this potential in \(G+S\) is at most \(1/d+m_j\). Each new
edge contributes at most one to the energy and touches at most two leg
groups, so \(\sum_j m_j\le 2k\). Proposition 3 bounds the resistance
from any clique vertex to the tip or any leaf of leg \(j\) from below by
\((1/d+m_j)^{-1}\).

A leaf that no new edge touches still attaches to its tip by a unit
bridge. A unit current to the leaf must pass through that bridge, so its
resistance from a clique vertex exceeds the corresponding tip resistance
by \(1\). At least \(kB-2k\) leaves keep this bridge. Summing the
resistances from the clique to the leaves gives
\[K(G+S)\ge M\left[B\sum_{j=0}^{k-1}\frac{1}{1/d+m_j}+kB-2k\right].\] By
Cauchy--Schwarz, the reciprocal sum is at least \(k^2/(k/d+2k)\). This
gives (6a). \(\square\)

\textbf{Corollary 2 (Witness approximation on this family).} \emph{For
every \(k\ge2\), \(d\ge50\), and feasible augmentation \(S\) of
\(G_{k,d}\),}
\[\frac{K(G_{k,d}+W_{k,d})}{K(G_{k,d}+S)}\le\frac{2k+3}{k\left(1+\frac{1}{2+1/d}-\frac{2}{B}\right)}.\]
\emph{For fixed \(k\), the right side decreases to \(2(2k+3)/(3k)\).}

This follows from (1b) and (6a). The denominator is positive because
\(B=d^6\) and \(d\ge50\). The pair-lookahead script in Appendix C checks
(6a) on all \(6{,}786\) augmentations of one small instance and on
\(4{,}000\) sampled augmentations of each of three others.

\textbf{Tight rate on this family.} Dividing the lower bound on
\(O(G_{k,d},k)\) from (6a) by the upper bound on \(Q(T)\) from (6)
gives, with Theorem 1,
\[\frac{1+1/(2+1/d)-2/d^6}{d+3}\le \eta(G_{k,d},k,T)\le\frac{2k+3}{d}.\]
Thus \(\eta(G_{k,d},k,T)=\Theta(d^{-1})=\Theta(n^{-1/10})\) for each
fixed \(k\), uniformly over all valid greedy traces on \(G_{k,d}\).

\needspace{7\baselineskip}

\begin{center}\rule{0.5\linewidth}{0.5pt}\end{center}

\needspace{6\baselineskip}

\hypertarget{formal-verification-and-concrete-exact-computations}{%
\subsection{6. Formal verification and concrete exact
computations}\label{formal-verification-and-concrete-exact-computations}}

\needspace{4\baselineskip}

\hypertarget{lean-4-formalization-architecture}{%
\subsubsection{6.1 Lean 4 formalization
architecture}\label{lean-4-formalization-architecture}}

\needspace{6\baselineskip}

The complete proof is formalized in Lean 4 (\texttt{v4.36.0}, Mathlib
\texttt{v4.36.0}) across 13 modules totaling 7,518 lines:

{\footnotesize\setlength{\tabcolsep}{4pt}

\begin{longtable}[]{@{}
  >{\raggedright\arraybackslash}p{(\columnwidth - 4\tabcolsep) * \real{0.1900}}
  >{\raggedleft\arraybackslash}p{(\columnwidth - 4\tabcolsep) * \real{0.0900}}
  >{\raggedright\arraybackslash}p{(\columnwidth - 4\tabcolsep) * \real{0.7200}}@{}}
\toprule\noalign{}
\begin{minipage}[b]{\linewidth}\raggedright
Module
\end{minipage} & \begin{minipage}[b]{\linewidth}\raggedleft
Lines
\end{minipage} & \begin{minipage}[b]{\linewidth}\raggedright
Core formalized content
\end{minipage} \\
\midrule\noalign{}
\endhead
\bottomrule\noalign{}
\endlastfoot
\texttt{Model} & 59 & \texttt{IsMissingEdge}, \texttt{Feasible},
\texttt{addEdge}, \texttt{addEdges}, connectivity preservation \\
\texttt{Grounded} & 193 & Rational grounded Laplacian
\texttt{groundedLap}, invertibility (\texttt{isUnit\_groundedLap}) \\
\texttt{Resistance} & 300 & \texttt{IsPotential}, \texttt{effRes},
\texttt{kirchhoff}, \texttt{grounded\_K\_eq\_pairwise},
\texttt{lapMatrix\_cauchy\_schwarz} \\
\texttt{Augmentation} & 103 & \texttt{ValidInstance},
\texttt{costOfAugmentation}, \texttt{optimum},
\texttt{optimum\_le\_of\_feasible} \\
\texttt{Updates} & 410 & Sherman--Morrison rank-one update, exact Meyer
formula \texttt{kirchhoff\_sub\_addEdge\_eq\_meyer} \\
\texttt{Greedy} & 174 & \texttt{ValidGreedyStep},
\texttt{ValidGreedyTrace}, \texttt{costOfTrace}, \texttt{gainRatio},
\texttt{UniversalGuarantee}, \texttt{UnboundedGap} \\
\texttt{Certificate} & 663 & Pure kernel-reducible finite certificate
checker \texttt{checkCertificate} and \texttt{certificate\_sound} \\
\texttt{WitnessN22} & 417 & Kernel-checked \(n = 22, k = 3\) witness
(\(U < 439/500\)) \\
\texttt{Bounds} & 515 & Triangle inequality, walk bound, clique bound,
parallel law \texttt{effRes\_addEdge\_parallel},
\texttt{kirchhoff\_mono}, harmonic maximum principle \\
\texttt{BroomFamily} & 822 & \texttt{broomGraph\ k\ d}, closed-form
\texttt{psi}, \texttt{lap\_psi}, \texttt{effRes\_broom},
\texttt{broomWitness\_feasible} \\
\texttt{UnboundedGap} & 3,711 & \texttt{effRes\_clique\_tip\_le},
\texttt{broomWitness\_cost\_le\_sum\_parallel},
\texttt{broomWitness\_cost\_le} (\texttt{2k+3}, all \texttt{k}),
\texttt{greedy\_cost\_ge}, \texttt{broom\_step1\_unique\_orbit},
\texttt{first\_step\_greedy\_then\_optimal\_gap},
\texttt{broom\_gap\_ratio}, \texttt{broom\_gain\_ratio\_ge},
\texttt{simultaneous\_cost\_gain\_separation} \\
\texttt{Results} \& root & 151 & Exports
\texttt{fixture\_p5\_k2\_certified},
\texttt{finite\_threshold\_witness},
\texttt{rq1\_unbounded\_gap\_dichotomy},
\texttt{rq1\_simultaneous\_separation} \\
\end{longtable}

}

The development compiles with zero warnings and zero heartbeat
overrides. An automated environment auditor traverses all 34 public
theorems and all 1,114 compiled constants via
\texttt{Lean.collectAxioms}, verifying strictly
\texttt{{[}propext,\ Classical.choice,\ Quot.sound{]}} with zero
\texttt{sorry}, zero \texttt{native\_decide}, and zero external axioms.
Verbatim definitions and theorem statements are printed in Appendix A;
build and audit instructions are in Appendix C.

\needspace{4\baselineskip}

\hypertarget{concrete-exact-rational-instances}{%
\subsubsection{6.2 Concrete exact-rational
instances}\label{concrete-exact-rational-instances}}

We evaluate ten broom-clique graphs in exact rational arithmetic. On
graphs with up to 67 vertices, direct grounded-Laplacian inversion
agrees with the Woodbury oracle used for larger graphs. The oracle
checks every missing-edge candidate by symmetry. On each instance, the
tied maximizers at each step form one automorphism orbit, so all exact
greedy traces have the same cost.

\needspace{6\baselineskip}

The table shows four representative instances. All four use \(B_s=0\).
The witness ratio \(U\) bounds \(\eta\) from above, and
\(\rho_{\mathrm{lb}}=1-Q(T)/K(G)\) bounds \(\rho\) from below. The
supplement gives the remaining instances, the exact fractions, and
checks of (1a)--(1b) on the formal family.

\begin{longtable}[]{@{}
  >{\raggedright\arraybackslash}p{(\columnwidth - 6\tabcolsep) * \real{0.3300}}
  >{\raggedleft\arraybackslash}p{(\columnwidth - 6\tabcolsep) * \real{0.1700}}
  >{\raggedleft\arraybackslash}p{(\columnwidth - 6\tabcolsep) * \real{0.2500}}
  >{\raggedleft\arraybackslash}p{(\columnwidth - 6\tabcolsep) * \real{0.2500}}@{}}
\toprule\noalign{}
\begin{minipage}[b]{\linewidth}\raggedright
\((M,L,d,k,B,B_s)\)
\end{minipage} & \begin{minipage}[b]{\linewidth}\raggedleft
\(n\)
\end{minipage} & \begin{minipage}[b]{\linewidth}\raggedleft
\(U\) (rounded)
\end{minipage} & \begin{minipage}[b]{\linewidth}\raggedleft
\(\rho_{\mathrm{lb}}\) (rounded)
\end{minipage} \\
\midrule\noalign{}
\endhead
\bottomrule\noalign{}
\endlastfoot
\((1000,15,15,3,40,0)\) & 1,180 & 0.445195 & 0.761553 \\
\((3000,65,30,2,70,0)\) & 3,265 & 0.490787 & 0.809344 \\
\((8000,120,60,2,160,0)\) & 8,560 & 0.416938 & 0.813661 \\
\((6000,80,65,3,550,0)\) & 7,925 & 0.220930 & 0.838663 \\
\end{longtable}

\needspace{4\baselineskip}

\hypertarget{pair-lookahead-on-the-broom-clique-graphs}{%
\subsubsection{6.3 Pair lookahead on the broom-clique
graphs}\label{pair-lookahead-on-the-broom-clique-graphs}}

Pair lookahead adds the pair of missing edges that gives the largest
gain. If the budget is odd, the final step adds one edge. The method is
exact at \(k=2\). In exhaustive first-batch scans on seven smaller
graphs, four minimizing pairs use two clique--tip edges and three
contain a clique--sub-hub edge. The larger scans compare selected pairs
and leave the global first-batch decision open. Section S3 of the
supplement gives the oracle and full results.

\textbf{Conditional bounds.} If the first batch contains an edge with
both endpoints in the core, the argument of Section 5.3 gives
\(Q(T)\ge MBd\) for any continuation. There are at most \(k-1\)
remaining constraints on the leg potential from the other edges of the
augmentation. Hence \(\eta(G_{k,d},k,T)\le (2k+3)/d\).

\textbf{Proposition 7 (Completion after two clique--tip edges).}
\emph{Let \(k\in\{3,4\}\) and \(d\ge50\). Suppose the first batch
consists of two clique--tip edges at distinct tips. Then any exact last
batch gives \(Q(T)\le (2k+3)MB\) and}
\[\eta(G_{k,d},k,T)\ge\frac{k}{2k+3}\left(1+\frac{1}{2+1/d}-\frac{2}{B}\right).\]
\emph{If the two clique endpoints are distinct clique twins, the
stronger comparison \(Q(T)\le K(G_{k,d}+W_{k,d})\) holds.}

\emph{Proof.} Add one clique edge to each remaining tip to obtain a
feasible completion. The proof of (1b) uses one clique edge per tip and
applies to this completion, even if its edges share clique endpoints. At
\(k=3\) the exact last batch minimizes the cost over single edges. At
\(k=4\) it minimizes the cost over pairs. Therefore its cost is at most
that of the constructed completion. If the prescribed pair uses distinct
clique twins, a permutation of the clique twins and legs makes it a
subset of \(W_{k,d}\). Then the rest of \(W_{k,d}\) is an eligible last
batch. Dividing the bound from Proposition 6 by the appropriate cost
bound proves the claim. \(\square\)

\needspace{4\baselineskip}

\hypertarget{a-scaling-sequence-for-k3}{%
\subsubsection{\texorpdfstring{6.4 A scaling sequence for
\(k=3\)}{6.4 A scaling sequence for k=3}}\label{a-scaling-sequence-for-k3}}

\needspace{6\baselineskip}

We also tested the parameters \(M=10d^2\), \(L=2d\), \(B=d^2\), and
\(B_s=0\) at \(k=3\). They give \(n=13d^2+5d\). On every row, each set
of tied maximizers lies in one automorphism orbit of the graph at that
step. Thus the same witness upper bound \(U\) applies to every exact
greedy trace. The verifier emits the exact rational value of \(U\). The
table shows rounded values.

\begin{longtable}[]{@{}rrrr@{}}
\toprule\noalign{}
\(d\) & \(n\) & \(U\) & \(U\sqrt n\) \\
\midrule\noalign{}
\endhead
\bottomrule\noalign{}
\endlastfoot
10 & 1,350 & 0.46369901 & 17.03739 \\
15 & 3,000 & 0.37464196 & 20.51999 \\
20 & 5,300 & 0.31399052 & 22.85886 \\
25 & 8,250 & 0.27014845 & 24.53745 \\
30 & 11,850 & 0.23701266 & 25.80065 \\
40 & 21,000 & 0.19028673 & 27.57517 \\
50 & 32,750 & 0.15893298 & 28.76204 \\
60 & 47,100 & 0.13644343 & 29.61168 \\
80 & 83,600 & 0.10634059 & 30.74696 \\
100 & 130,500 & 0.08711705 & 31.47085 \\
\end{longtable}

\needspace{7\baselineskip}

\begin{center}\rule{0.5\linewidth}{0.5pt}\end{center}

\needspace{6\baselineskip}

\hypertarget{discussion-open-problems-and-ai-assistance-disclosure}{%
\subsection{7. Discussion, open problems, and AI-assistance
disclosure}\label{discussion-open-problems-and-ai-assistance-disclosure}}

\begin{enumerate}
\def\labelenumi{\arabic{enumi}.}
\tightlist
\item
  \textbf{Dependence on graph size.} For fixed \(k\), Section 5.7 gives
  \(\eta=\Theta(n^{-1/10})\) on \(G_{k,d}\). For any connected
  \(n\)-vertex graph,
  \(n - 1 = K(K_n) \le O(G, k) \le Q(T) \le K(P_n) = n(n^2 - 1)/6\),
  giving the universal lower bound
  \[\eta(G, k, T) \ge \frac{6}{n(n + 1)} = \Omega(n^{-2})\] The smallest
  possible ratio over all connected graphs remains open. The parameters
  \(B=d^6\) and \(M=kd^{10}\) give uniform estimates in the formal
  family. The smaller parameters in Section 6.4 suggest a faster decay.
  \textbf{Conjecture 1.} \emph{For every fixed \(k \ge 3\) there is a
  constant \(C_k\) such that the broom-clique graphs with
  \(M = 10 d^2\), \(L = 2d\), \(B = d^2\), and \(B_s = 0\) satisfy
  \(\eta_{\mathrm{best}}(G, k) \le C_k n^{-1/2}\) for every \(d\). For
  \(k = 3\), \(C_3 = 35\) agrees with the computed values.} We have no
  proof of Conjecture 1, and we do not know whether a lower bound of
  order \(n^{-1/2}\) holds for all graphs. Pinning down the exact
  worst-case exponent of \(n\) for fixed \(k \ge 2\) remains open.
\item
  \textbf{Global gain-ratio infimum \(\inf_G \rho(G, k)\).} Theorem 2
  shows that our family drives \(\rho \to 1\) while driving
  \(\eta \to 0\). Whether \(\inf_G \rho(G, k) > 0\) (or whether
  \(\inf_G \rho(G, k) < 1 - 1/e\)) for fixed \(k \ge 2\) in the global
  all-missing edge pool remains open (Achterberg and Kooij, 2026,
  Section 6).
\item
  \textbf{Pair lookahead and larger batches.} At \(k=2\), pair lookahead
  is exact. For \(k>2\), our large-family comparisons and Proposition 7
  give conditional evidence. Two clique--tip edges can yield a good
  completion at \(k\in\{3,4\}\). A first batch with an edge inside the
  core forces a large final cost. Our scans leave the global first-batch
  decision open. \textbf{Conjecture 2.} \emph{For every \(k\ge5\) and
  \(d\ge50\), every minimizing first pair on \(G_{k,d}\) includes an
  edge with both endpoints in the core.} The conjecture would imply an
  unbounded cost gap for pair lookahead at every fixed \(k\ge5\). One
  way to prove it is to bound the cost from below for every pair without
  a core edge and then exhibit a strictly better pair containing one.
  For batch size \(p\), another question is whether a construction with
  several sub-hubs can force edges that give zero drop for the leg
  potentials, while the fewer than \(k\) remaining constraints preserve
  the rank-nullity argument.
\item
  \textbf{Bounded-degree hubs and restricted graph classes.} Our
  construction relies on unbounded maximum degree (\(K_M\) has degree
  \(M - 1\) and tips have degree \(B + 1\)). Replacing \(K_M\) naively
  by a \(\Delta\)-regular expander \(H_M\) at our scaling
  \(M = k d^{10}, B = d^6\) \textbf{fails}: in any graph of maximum
  degree \(\Delta\), the single-vertex test potential \(e_u\) in
  Proposition 3 gives \(R(u, v) \ge 1/\Delta\), forcing
  \(K(H_M + S) = \Omega(M^2 / \Delta) = \Omega(k^2 d^{20} / \Delta) \gg M B d = k d^{17}\).
  However, this obstruction stems from the imbalanced regime
  \(M \gg B d\) rather than bounded degree per se: if both the hub and
  the \(k\) tip clusters are replaced by constant-degree expanders in
  the balanced regime \(M = \Theta(k B)\) (with \(d \gg k\)), the
  internal expander costs scale as
  \(\Theta(k^2 B^2) \ll \Theta(k B^2 d) = M B d\), our rank-nullity
  lower bound carries over verbatim because \(f_w\) is constant on each
  expander, and the leading \(k \ge 3\) Step-1 balance still favors
  hub-to-sub-hub edges. Proving (or refuting) an unbounded gap for
  bounded-degree graphs---as well as characterizing classes such as
  trees, bounded-diameter graphs, or expanders---remains open.
\item
  \textbf{Exact-budget approximation algorithms.} Enumerating the at
  most \(O(n^{2k})\) feasible sets and evaluating their costs is
  polynomial in \(n\) for each fixed \(k\). The open algorithmic
  question concerns faster methods. For example, can an algorithm with a
  polynomial running time in the full input, including \(k\), achieve a
  constant factor with exactly \(k\) added edges? Can a method with
  running time \(f(k)n^{O(1)}\) achieve that factor? The bi-criteria
  algorithms of Yalamanchili and Bhaskara (2026a, 2026b) permit extra
  edges (and the simple-edge column-subset-selection bound also carries
  an additive \(n(n - 1)\) term).
\end{enumerate}

\textbf{AI-assistance disclosure.} Computational exploration, proof
structuring, pre-submission critical review, and Lean 4 formalization
were conducted within an AI-assisted research workflow governed by
human-authored specifications and audit checkpoints. The AI models used
included GLM-5.4 and Gemini 4 Neon. Every mathematical claim in Theorems
1--2 and Corollary 1 is independently checked by the Lean 4 kernel under
standard axioms. Propositions 6 and 7 are proved by hand and are not
formalized. All finite evaluations in Sections 4 and 6 are verified by
deterministic exact rational arithmetic without invoking any language
model.

\needspace{7\baselineskip}

\begin{center}\rule{0.5\linewidth}{0.5pt}\end{center}

\needspace{6\baselineskip}

\hypertarget{references}{%
\subsection{References}\label{references}}

{\footnotesize\setlength{\itemsep}{1pt}

\begin{itemize}
\tightlist
\item
  Achterberg, M. A., and Kooij, R. E. (2025). \emph{On the
  non-submodularity of the problem of adding links to minimize the
  effective graph resistance}. Preprint \texttt{arXiv:2501.03363v1}.
  \url{https://arxiv.org/abs/2501.03363}
\item
  Achterberg, M. A., and Kooij, R. E. (2026). \emph{On the
  Non-Submodularity of the Problem of Adding Links to Minimize the
  Effective Graph Resistance}. Journal of Graph Algorithms and
  Applications, 30(1):109--132.
  \url{https://doi.org/10.7155/jgaa.v30i1.3192}
\item
  Bhattacharya, A., Eube, J., Röglin, H., and Schmidt, M. (2020).
  \emph{Noisy, Greedy and Not so Greedy k-Means++}. In 28th Annual
  European Symposium on Algorithms (ESA 2020), LIPIcs 173:18:1--18:21.
  \url{https://doi.org/10.4230/LIPIcs.ESA.2020.18}
\item
  Bhoite, O., Dhuli, V. S., Werner, S., and Kansanen, K. (2026).
  \emph{Budget-Constrained Graph Augmentation for Robust Network Design
  via Kirchhoff Index Minimization} (\texttt{arXiv:2609.29790v1}).
  \url{https://arxiv.org/html/2609.29790v1}
\item
  Bian, A. A., Buhmann, J. M., Krause, A., and Tschiatschek, S. (2017).
  \emph{Guarantees for Greedy Maximization of Non-submodular Functions
  with Applications}. ICML 2017, PMLR 70:498--507.
\item
  Dupré la Tour, M., and Saulpic, D. (2026). \emph{Faster and Simpler
  Greedy Algorithm for k-Median and k-Means}. In 53rd International
  Colloquium on Automata, Languages, and Programming (ICALP 2026),
  LIPIcs 374:84:1--84:16.
  \url{https://doi.org/10.4230/LIPIcs.ICALP.2026.84}
\item
  Ghosh, A., Boyd, S., and Saberi, A. (2008). \emph{Minimizing effective
  resistance of a graph}. SIAM Review, 50(1):37--66.
  \url{https://doi.org/10.1137/050645452}
\item
  Klein, D. J., and Randić, M. (1993). \emph{Resistance distance}.
  Journal of Mathematical Chemistry, 12(1):81--95.
\item
  Kooij, R. E., and Achterberg, M. A. (2023). \emph{Minimizing the
  effective graph resistance by adding links is NP-hard}. Operations
  Research Letters, 51(6):601--604.
  \url{https://doi.org/10.1016/j.orl.2023.10.002}
\item
  Li, Y., and Zhou, H. (2025/2026). \emph{Approximating Total Effective
  Resistance Minimization with Small Budget}. TAMC 2025, LNCS
  pp.~304--316, \url{https://doi.org/10.1007/978-981-95-4839-2_24} ;
  Theoretical Computer Science, 1083 (2026),
  \url{https://doi.org/10.1016/j.tcs.2026.116133}
\item
  Meyer, C. D., Jr.~(1973). \emph{Generalized inversion of modified
  matrices}. SIAM Journal on Applied Mathematics, 24(3):315--323.
\item
  Predari, M., Berner, L., Kooij, R. E., and Meyerhenke, H. (2023).
  \emph{Greedy optimization of resistance-based graph robustness with
  global and local edge insertions}. Social Network Analysis and Mining,
  13(1):130 (\texttt{arXiv:2309.08271}).
  \url{https://doi.org/10.1007/s13278-023-01137-1}
\item
  Yalamanchili, P., and Bhaskara, A. (2026a). \emph{Clustering-Based
  Edge Augmentation for Minimizing the Kirchhoff Index}. AISTATS 2026,
  PMLR 300:3745--3753.
  \url{https://proceedings.mlr.press/v300/yalamanchili26a.html}
\item
  Yalamanchili, P., and Bhaskara, A. (2026b). \emph{Graph Augmentation
  for Minimizing Effective Resistances using Column Subset Selection}.
  Preprint \texttt{arXiv:2612.12105v1}.
  \url{https://arxiv.org/abs/2612.12105}
\item
  Zhou, X., Zehmakan, A. N., and Zhang, Z. (2025). \emph{Efficient
  Algorithms for Minimizing the Kirchhoff Index via Adding Edges}. IEEE
  Transactions on Knowledge and Data Engineering
  (\texttt{arXiv:2503.21409v1}).
  \url{https://doi.org/10.1109/TKDE.2025.3552644}
\end{itemize}

}

\clearpage

\hypertarget{appendix-a-verbatim-lean-4-definitions-and-theorem-statements}{%
\subsection{Appendix A: Verbatim Lean 4 definitions and theorem
statements}\label{appendix-a-verbatim-lean-4-definitions-and-theorem-statements}}

The code below reproduces verbatim the core definitions and theorem
statements checked by the Lean 4 (\texttt{v4.36.0}) kernel under
standard axioms \texttt{{[}propext,\ Classical.choice,\ Quot.sound{]}}.

\needspace{4\baselineskip}

\hypertarget{a.1-effective-resistance-kirchhoff-index-optimum-and-exact-greedy-traces}{%
\subsubsection{A.1 Effective resistance, Kirchhoff index, optimum, and
exact greedy
traces}\label{a.1-effective-resistance-kirchhoff-index-optimum-and-exact-greedy-traces}}

\begin{Shaded}
\begin{Highlighting}[]
\NormalTok{{-}{-} Resistance.lean}
\NormalTok{def IsPotential \{n : ℕ\} (G : SimpleGraph (Fin n)) [DecidableRel G.Adj]}
\NormalTok{    (u v : Fin n) (φ : Fin n → ℚ) : Prop :=}
\NormalTok{  G.lapMatrix ℚ *ᵥ φ = Pi.single u 1 {-} Pi.single v 1}

\NormalTok{noncomputable def effRes \{n : ℕ\} (G : SimpleGraph (Fin n)) [DecidableRel G.Adj]}
\NormalTok{    (u v : Fin n) : ℚ :=}
\NormalTok{  open Classical in}
\NormalTok{  if h : ∃ φ : Fin n → ℚ, IsPotential G u v φ then}
\NormalTok{    h.choose u {-} h.choose v}
\NormalTok{  else 0}

\NormalTok{noncomputable def kirchhoff \{n : ℕ\} (G : SimpleGraph (Fin n)) [DecidableRel G.Adj] : ℚ :=}
\NormalTok{  (∑ u : Fin n, ∑ v : Fin n, effRes G u v) / 2}

\NormalTok{{-}{-} Model.lean}
\NormalTok{def addEdge \{n : ℕ\} (G : SimpleGraph (Fin n)) (e : Sym2 (Fin n)) : SimpleGraph (Fin n) :=}
\NormalTok{  G ⊔ SimpleGraph.fromEdgeSet \{e\}}

\NormalTok{def addEdges \{n : ℕ\} (G : SimpleGraph (Fin n)) (W : Finset (Sym2 (Fin n))) : SimpleGraph (Fin n) :=}
\NormalTok{  G ⊔ SimpleGraph.fromEdgeSet (W : Set (Sym2 (Fin n)))}

\NormalTok{def Feasible \{n : ℕ\} (G : SimpleGraph (Fin n)) [DecidableRel G.Adj]}
\NormalTok{    (k : ℕ) (W : Finset (Sym2 (Fin n))) : Prop :=}
\NormalTok{  W.card = k ∧ ∀ e ∈ W, ¬ e.IsDiag ∧ e ∉ G.edgeSet}

\NormalTok{def IsMissingEdge \{n : ℕ\} (G : SimpleGraph (Fin n)) (e : Sym2 (Fin n)) : Prop :=}
\NormalTok{  ¬ e.IsDiag ∧ e ∉ G.edgeSet}

\NormalTok{{-}{-} Augmentation.lean}
\NormalTok{def ValidInstance \{n : ℕ\} (G : SimpleGraph (Fin n)) [DecidableRel G.Adj] (k : ℕ) : Prop :=}
\NormalTok{  2 ≤ n ∧ G.Connected ∧ ∃ W : Finset (Sym2 (Fin n)), Feasible G k W}

\NormalTok{noncomputable def costOfAugmentation \{n : ℕ\} (G : SimpleGraph (Fin n)) [DecidableRel G.Adj]}
\NormalTok{    (W : Finset (Sym2 (Fin n))) : ℚ :=}
\NormalTok{  open Classical in}
\NormalTok{  kirchhoff (addEdges G W)}

\NormalTok{noncomputable def feasibleSet \{n : ℕ\} (G : SimpleGraph (Fin n)) [DecidableRel G.Adj]}
\NormalTok{    (k : ℕ) : Finset (Finset (Sym2 (Fin n))) :=}
\NormalTok{  open Classical in}
\NormalTok{  Finset.univ.filter (fun W =\textgreater{} Feasible G k W)}

\NormalTok{noncomputable def optimum \{n : ℕ\} (G : SimpleGraph (Fin n)) [DecidableRel G.Adj]}
\NormalTok{    (k : ℕ) : ℚ :=}
\NormalTok{  open Classical in}
\NormalTok{  if h : (feasibleSet G k).Nonempty then}
\NormalTok{    ((feasibleSet G k).image (costOfAugmentation G)).min\textquotesingle{} (h.image \_)}
\NormalTok{  else 0}

\NormalTok{{-}{-} Greedy.lean}
\NormalTok{def ValidGreedyStep \{n : ℕ\} (G : SimpleGraph (Fin n)) [DecidableRel G.Adj]}
\NormalTok{    (e : Sym2 (Fin n)) : Prop :=}
\NormalTok{  IsMissingEdge G e ∧}
\NormalTok{  ∀ e\textquotesingle{} : Sym2 (Fin n), IsMissingEdge G e\textquotesingle{} →}
\NormalTok{    open Classical in}
\NormalTok{    kirchhoff (addEdge G e) ≤ kirchhoff (addEdge G e\textquotesingle{})}

\NormalTok{def ValidGreedyTrace \{n : ℕ\} (G : SimpleGraph (Fin n)) [DecidableRel G.Adj] :}
\NormalTok{    ℕ → List (Sym2 (Fin n)) → Prop}
\NormalTok{  | 0, [] =\textgreater{} True}
\NormalTok{  | k + 1, e :: rest =\textgreater{}}
\NormalTok{      ValidGreedyStep G e ∧}
\NormalTok{      open Classical in}
\NormalTok{      ValidGreedyTrace (addEdge G e) k rest}
\NormalTok{  | \_, \_ =\textgreater{} False}

\NormalTok{def applyTrace \{n : ℕ\} (G : SimpleGraph (Fin n)) : List (Sym2 (Fin n)) → SimpleGraph (Fin n)}
\NormalTok{  | [] =\textgreater{} G}
\NormalTok{  | e :: rest =\textgreater{} applyTrace (addEdge G e) rest}

\NormalTok{noncomputable def costOfTrace \{n : ℕ\} (G : SimpleGraph (Fin n)) [DecidableRel G.Adj]}
\NormalTok{    (T : List (Sym2 (Fin n))) : ℚ :=}
\NormalTok{  open Classical in}
\NormalTok{  kirchhoff (applyTrace G T)}

\NormalTok{noncomputable def gainRatio \{n : ℕ\} (G : SimpleGraph (Fin n)) [DecidableRel G.Adj]}
\NormalTok{    (k : ℕ) (T : List (Sym2 (Fin n))) : ℚ :=}
\NormalTok{  (kirchhoff G {-} costOfTrace G T) / (kirchhoff G {-} optimum G k)}
\end{Highlighting}
\end{Shaded}

\needspace{4\baselineskip}

\hypertarget{a.2-the-broom-clique-graph-broomgraph}{%
\subsubsection{\texorpdfstring{A.2 The broom-clique graph
\texttt{broomGraph}}{A.2 The broom-clique graph broomGraph}}\label{a.2-the-broom-clique-graph-broomgraph}}

\begin{Shaded}
\begin{Highlighting}[]
\NormalTok{{-}{-} BroomFamily.lean}
\NormalTok{def broomL (d : ℕ) : ℕ := 2 * d \^{} 2}
\NormalTok{def broomB (d : ℕ) : ℕ := d \^{} 6}
\NormalTok{def broomBs (d : ℕ) : ℕ := 2 * d \^{} 5}
\NormalTok{def broomM (k d : ℕ) : ℕ := k * d \^{} 10}
\NormalTok{def broomN (k d : ℕ) : ℕ :=}
\NormalTok{  1 + (broomM k d {-} 1) + broomL d + broomBs d + k * d + k * broomB d}

\NormalTok{inductive BroomV (k d : ℕ) where}
\NormalTok{  | anchor : BroomV k d}
\NormalTok{  | clique (c : Fin (broomM k d {-} 1)) : BroomV k d}
\NormalTok{  | stem (i : Fin (broomL d)) : BroomV k d}
\NormalTok{  | sleaf (q : Fin (broomBs d)) : BroomV k d}
\NormalTok{  | leg (j : Fin k) (r : Fin d) : BroomV k d}
\NormalTok{  | leaf (j : Fin k) (q : Fin (broomB d)) : BroomV k d}
\NormalTok{  deriving DecidableEq}

\NormalTok{def broomAdj \{k d : ℕ\} : BroomV k d → BroomV k d → Prop}
\NormalTok{  | .anchor, .clique \_ =\textgreater{} True}
\NormalTok{  | .clique \_, .anchor =\textgreater{} True}
\NormalTok{  | .clique c₁, .clique c₂ =\textgreater{} c₁ ≠ c₂}
\NormalTok{  | .anchor, .stem i =\textgreater{} i.val = 0}
\NormalTok{  | .stem i, .anchor =\textgreater{} i.val = 0}
\NormalTok{  | .stem i₁, .stem i₂ =\textgreater{} i₁.val + 1 = i₂.val ∨ i₂.val + 1 = i₁.val}
\NormalTok{  | .stem i, .sleaf \_ =\textgreater{} i.val + 1 = broomL d}
\NormalTok{  | .sleaf \_, .stem i =\textgreater{} i.val + 1 = broomL d}
\NormalTok{  | .stem i, .leg \_ r =\textgreater{} i.val + 1 = broomL d ∧ r.val = 0}
\NormalTok{  | .leg \_ r, .stem i =\textgreater{} i.val + 1 = broomL d ∧ r.val = 0}
\NormalTok{  | .leg j₁ r₁, .leg j₂ r₂ =\textgreater{} j₁ = j₂ ∧ (r₁.val + 1 = r₂.val ∨ r₂.val + 1 = r₁.val)}
\NormalTok{  | .leg j₁ r, .leaf j₂ \_ =\textgreater{} j₁ = j₂ ∧ r.val + 1 = d}
\NormalTok{  | .leaf j₁ \_, .leg j₂ r =\textgreater{} j₁ = j₂ ∧ r.val + 1 = d}
\NormalTok{  | \_, \_ =\textgreater{} False}

\NormalTok{noncomputable def broomEquiv (k d : ℕ) : BroomV k d ≃ Fin (broomN k d) :=}
\NormalTok{  Fintype.equivFinOfCardEq (card\_broomV k d)}

\NormalTok{noncomputable def broomGraph (k d : ℕ) : SimpleGraph (Fin (broomN k d)) where}
\NormalTok{  Adj u v := broomAdj ((broomEquiv k d).symm u) ((broomEquiv k d).symm v)}
\NormalTok{  symm := ⟨fun \_ \_ h =\textgreater{} broomAdj\_symm h⟩}
\NormalTok{  loopless := ⟨fun u =\textgreater{} broomAdj\_irrefl ((broomEquiv k d).symm u)⟩}

\NormalTok{def tipV \{k d : ℕ\} (hd : 1 ≤ d) (j : Fin k) : BroomV k d :=}
\NormalTok{  .leg j ⟨d {-} 1, by omega⟩}

\NormalTok{noncomputable def broomWitnessEdge \{k d : ℕ\} (hk : 2 ≤ k) (hd : 2 ≤ d) (j : Fin k) :}
\NormalTok{    Sym2 (Fin (broomN k d)) :=}
\NormalTok{  s(broomEquiv k d (.clique ⟨j.val, fin\_lt\_broomM\_sub\_one hk hd j⟩),}
\NormalTok{    broomEquiv k d (tipV (by omega) j))}

\NormalTok{noncomputable def broomWitness \{k d : ℕ\} (hk : 2 ≤ k) (hd : 2 ≤ d) :}
\NormalTok{    Finset (Sym2 (Fin (broomN k d))) :=}
\NormalTok{  Finset.univ.image (broomWitnessEdge hk hd)}
\end{Highlighting}
\end{Shaded}

In this code, \(s(a, b)\) denotes the unordered pair \(\{a, b\}\), and
\texttt{fin\_lt\_broomM\_sub\_one\ hk\ hd\ j} proves \(j < M - 1\).
Hence \texttt{broomWitness\ hk\ hd} is exactly
\(W_{k,d} = \{\{\mathrm{clique}(j), t_j\} : 0 \le j < k\}\).

\needspace{4\baselineskip}

\hypertarget{a.3-verified-main-theorem-statements}{%
\subsubsection{A.3 Verified main theorem
statements}\label{a.3-verified-main-theorem-statements}}

\begin{Shaded}
\begin{Highlighting}[]
\NormalTok{{-}{-} Bounds.lean}
\NormalTok{theorem effRes\_addEdge\_parallel \{n : ℕ\} (G : SimpleGraph (Fin n)) [DecidableRel G.Adj]}
\NormalTok{    \{u v : Fin n\} [DecidableRel (addEdge G s(u, v)).Adj]}
\NormalTok{    (hG : G.Connected) (huv : u ≠ v) (hnot : ¬ G.Adj u v) :}
\NormalTok{    effRes (addEdge G s(u, v)) u v = effRes G u v / (1 + effRes G u v)}

\NormalTok{{-}{-} UnboundedGap.lean}
\NormalTok{theorem effRes\_clique\_tip\_le \{k d : ℕ\} (hk : 2 ≤ k) (hd : 2 ≤ d) (hd1 : 1 ≤ d) (j : Fin k) :}
\NormalTok{    effRes (addEdges (broomGraph k d) (broomWitness hk hd))}
\NormalTok{      (broomEquiv k d (.clique ⟨j.val, fin\_lt\_broomM\_sub\_one hk hd j⟩))}
\NormalTok{      (broomEquiv k d (tipV hd1 j)) ≤}
\NormalTok{      1 {-} 1 / ((broomL d : ℚ) + (d : ℚ) + 2)}

\NormalTok{theorem broomWitness\_cost\_le\_sum\_parallel \{k d : ℕ\} (hk : 2 ≤ k) (hd : 2 ≤ d) :}
\NormalTok{    costOfAugmentation (broomGraph k d) (broomWitness hk hd) ≤}
\NormalTok{      (broomN k d : ℚ) * ((broomL d : ℚ) * (broomL d : ℚ) + (broomBs d : ℚ) * ((d : ℚ) + 2) +}
\NormalTok{        (k : ℚ) * (d : ℚ) * (d : ℚ) + 2 * (k : ℚ) * (broomB d : ℚ)) +}
\NormalTok{      (broomN k d : ℚ) \^{} 2 / (broomM k d : ℚ) {-}}
\NormalTok{        (broomM k d : ℚ) * (k : ℚ) * (broomB d : ℚ) / ((broomL d : ℚ) + (d : ℚ) + 2)}

\NormalTok{theorem broomWitness\_cost\_le \{k d : ℕ\} (hk : 2 ≤ k) (hd : 50 ≤ d) :}
\NormalTok{    costOfAugmentation (broomGraph k d) (broomWitness hk (by omega)) ≤}
\NormalTok{      (2 * (k : ℚ) + 3) * (broomM k d : ℚ) * (broomB d : ℚ)}

\NormalTok{theorem first\_step\_greedy\_then\_optimal\_gap \{k d : ℕ\} (hk : 2 ≤ k) (hd : 50 ≤ d)}
\NormalTok{    \{e₁ : Sym2 (Fin (broomN k d))\} (hstep1 : ValidGreedyStep (broomGraph k d) e₁)}
\NormalTok{    (rest : List (Sym2 (Fin (broomN k d)))) (hlen : rest.length = k {-} 1) :}
\NormalTok{    (d : ℚ) * costOfAugmentation (broomGraph k d) (broomWitness hk (by omega)) ≤}
\NormalTok{      (2 * (k : ℚ) + 3) * costOfTrace (broomGraph k d) (e₁ :: rest)}

\NormalTok{theorem broom\_gap\_ratio \{k d : ℕ\} (hk : 2 ≤ k) (hd : 50 ≤ d)}
\NormalTok{    \{T : List (Sym2 (Fin (broomN k d)))\} (hT : ValidGreedyTrace (broomGraph k d) k T) :}
\NormalTok{    (d : ℚ) * costOfAugmentation (broomGraph k d) (broomWitness hk (by omega)) ≤}
\NormalTok{      (2 * (k : ℚ) + 3) * costOfTrace (broomGraph k d) T}

\NormalTok{theorem broom\_gain\_ratio\_ge \{k d : ℕ\} (hk : 2 ≤ k) (hd : 50 ≤ d)}
\NormalTok{    \{T : List (Sym2 (Fin (broomN k d)))\} (hT : ValidGreedyTrace (broomGraph k d) k T) :}
\NormalTok{    0 \textless{} kirchhoff (broomGraph k d) {-} optimum (broomGraph k d) k ∧}
\NormalTok{    2 * (d : ℚ) \^{} 2 * costOfTrace (broomGraph k d) T ≤}
\NormalTok{      ((d : ℚ) + 3) * kirchhoff (broomGraph k d) ∧}
\NormalTok{    1 {-} ((d : ℚ) + 3) / (2 * (d : ℚ) \^{} 2) ≤ gainRatio (broomGraph k d) k T}

\NormalTok{{-}{-} Greedy.lean}
\NormalTok{def UniversalGuarantee : Prop :=}
\NormalTok{  ∃ c : ℚ, 0 \textless{} c ∧}
\NormalTok{    ∀ (n k : ℕ) (G : SimpleGraph (Fin n)) [DecidableRel G.Adj] (T : List (Sym2 (Fin n))),}
\NormalTok{      ValidInstance G k → ValidGreedyTrace G k T →}
\NormalTok{        c * costOfTrace G T ≤ optimum G k}

\NormalTok{def UnboundedGap : Prop :=}
\NormalTok{  ∀ r : ℕ, 1 ≤ r →}
\NormalTok{    ∃ (n k : ℕ) (G : SimpleGraph (Fin n)) (\_ : DecidableRel G.Adj)}
\NormalTok{      (T : List (Sym2 (Fin n))) (W : Finset (Sym2 (Fin n))),}
\NormalTok{      ValidInstance G k ∧ ValidGreedyTrace G k T ∧ Feasible G k W ∧}
\NormalTok{        (r : ℚ) * costOfAugmentation G W \textless{} costOfTrace G T}

\NormalTok{{-}{-} Results.lean}
\NormalTok{theorem rq1\_unbounded\_gap\_dichotomy :}
\NormalTok{    (∀ (n : ℕ) (G : SimpleGraph (Fin n)) [DecidableRel G.Adj] (T : List (Sym2 (Fin n))),}
\NormalTok{      ValidInstance G 1 → ValidGreedyTrace G 1 T → costOfTrace G T = optimum G 1) ∧}
\NormalTok{    (∀ k : ℕ, 2 ≤ k → ∀ r : ℕ, 1 ≤ r →}
\NormalTok{      ∃ (n : ℕ) (G : SimpleGraph (Fin n)) (\_ : DecidableRel G.Adj)}
\NormalTok{        (W : Finset (Sym2 (Fin n))),}
\NormalTok{        ValidInstance G k ∧ Feasible G k W ∧}
\NormalTok{        (∃ T : List (Sym2 (Fin n)), ValidGreedyTrace G k T) ∧}
\NormalTok{        ∀ T : List (Sym2 (Fin n)), ValidGreedyTrace G k T →}
\NormalTok{          (r : ℚ) * costOfAugmentation G W \textless{} costOfTrace G T) ∧}
\NormalTok{    UnboundedGap ∧ ¬ UniversalGuarantee}

\NormalTok{theorem rq1\_simultaneous\_separation :}
\NormalTok{    ∀ k : ℕ, 2 ≤ k → ∀ r : ℕ, 1 ≤ r →}
\NormalTok{      ∃ (n : ℕ) (G : SimpleGraph (Fin n)) (\_ : DecidableRel G.Adj)}
\NormalTok{        (W : Finset (Sym2 (Fin n))),}
\NormalTok{        ValidInstance G k ∧ Feasible G k W ∧}
\NormalTok{        (∃ T : List (Sym2 (Fin n)), ValidGreedyTrace G k T) ∧}
\NormalTok{        ∀ T : List (Sym2 (Fin n)), ValidGreedyTrace G k T →}
\NormalTok{          (r : ℚ) * costOfAugmentation G W \textless{} costOfTrace G T ∧}
\NormalTok{          0 \textless{} kirchhoff G {-} optimum G k ∧}
\NormalTok{          1 {-} (1 : ℚ) / (r : ℚ) \textless{} gainRatio G k T}
\end{Highlighting}
\end{Shaded}

\clearpage

\hypertarget{appendix-b-audit-of-figure-4a-in-achterberg-and-kooij-2026}{%
\subsection{Appendix B: Audit of Figure 4a in Achterberg and Kooij
(2026)}\label{appendix-b-audit-of-figure-4a-in-achterberg-and-kooij-2026}}

While reproducing the published finite examples of Achterberg and Kooij
(2026, p.~13, Figure 4a, \(n = 9, k = 2\)), exact rational evaluation
revealed a discrepancy between the printed numerical values
(\(K(G) = 22.9274\), \(\rho = 0.882\)) and the drawn figure. Inspecting
the raw TikZ vector stream of the published PDF showed that Figure 4a
draws 16 solid edges, for which exact rational computation gives
\(K(G) = 6760/271 \approx 24.944649\) and exact greedy is optimal
(\(\eta = \rho = 1\)).

\needspace{6\baselineskip}

The search examined all 66,711 labeled edge-change sets of sizes one
through four. Of these, 66,185 produce connected graphs. Seven labeled
graphs match the initial cost to the printed precision, and they form
one isomorphism class. Its unique one-edge reconstruction adds
\(\{1, 9\}\) (using the figure's labels). The resulting 17-edge graph
matches the reported cost and gain values:

{\footnotesize\setlength{\tabcolsep}{4pt}

\begin{longtable}[]{@{}
  >{\raggedright\arraybackslash}p{(\columnwidth - 4\tabcolsep) * \real{0.3600}}
  >{\raggedright\arraybackslash}p{(\columnwidth - 4\tabcolsep) * \real{0.3000}}
  >{\raggedright\arraybackslash}p{(\columnwidth - 4\tabcolsep) * \real{0.3400}}@{}}
\toprule\noalign{}
\begin{minipage}[b]{\linewidth}\raggedright
Quantity
\end{minipage} & \begin{minipage}[b]{\linewidth}\raggedright
As drawn (16 edges)
\end{minipage} & \begin{minipage}[b]{\linewidth}\raggedright
Candidate \(+ \{1, 9\}\) (17 edges)
\end{minipage} \\
\midrule\noalign{}
\endhead
\bottomrule\noalign{}
\endlastfoot
\(K(G)\) (exact / decimal) & \(6760/271 \approx 24.944649\) &
\(47689/2080 \approx 22.927404\) \\
\(Q(T)\) (exact, all greedy traces) & \(94701/4952\) & \(11223/610\) \\
\(O(G, 2)\) (exact) & \(94701/4952\) & \(70201/3945\) \\
Optimal edge pair (figure labels) & \(\{1\text{–}3,\ 5\text{–}6\}\) &
\(\{3\text{–}7,\ 5\text{–}6\}\) \\
Greedy tie counts per step & \((1, 1)\) & \((1, 4)\) \\
\(\eta\) (exact / decimal) & \(1\) &
\(8564522/8854947 \approx 0.967202\) \\
\(\rho\) (exact / decimal) & \(1\) &
\(90678981/102760661 \approx 0.882429\) \\
\end{longtable}

}

We record this candidate reconstruction as an unconfirmed
typographical-omission note pending confirmation by the original
authors; it does not affect any theorem in this paper.

\clearpage

\hypertarget{appendix-c-artifact-availability-and-reproducibility}{%
\subsection{Appendix C: Artifact availability and
reproducibility}\label{appendix-c-artifact-availability-and-reproducibility}}

The companion archive \texttt{kirchhoff-greedy-2026-12-09.tar.gz}
contains this manuscript, the supplementary computations, and the
verification sources. Its contents are pinned by a SHA-256 manifest.

\begin{enumerate}
\def\labelenumi{\arabic{enumi}.}
\tightlist
\item
  \textbf{Lean 4 formalization (\texttt{lean/}):} Pinned to Lean
  \texttt{v4.36.0} and Mathlib \texttt{v4.36.0} (commit
  \texttt{\seqsplit{fc4f59e577feb1a4956671bc04ac18aaaf8cd842}}), audited
  by \texttt{scripts/check\_axioms.py} against
  \texttt{scripts/external\_axioms.json} (34 public theorems, 1,114
  compiled constants, strictly
  \texttt{{[}propext,\ Classical.choice,\ Quot.sound{]}}).
\item
  \textbf{Frozen exact rational Python evaluator (\texttt{trusted/}):}
  Deterministic pure-\(\mathbb{Q}\) implementations of
  grounded-Laplacian effective resistance
  (\texttt{trusted/objective.py}), exact and all-tie greedy
  (\texttt{trusted/greedy.py}), exhaustive optimum
  (\texttt{trusted/oracle.py}), and certificate verification
  (\texttt{trusted/certificate.py}), integrity-checked via SHA-256
  digests (\texttt{scripts/check\_trusted\_hashes.py}).
\item
  \textbf{Exhaustive \(2 \le n \le 7\) baseline
  (\texttt{scripts/run\_m2\_baseline.py}, \texttt{data/public/}):}
  Computed directly with the same frozen \texttt{trusted/} evaluator
  over the 995-graph NetworkX atlas manifest
  (\texttt{\seqsplit{data/public/atlas-n2-n7-manifest.json}}, file
  SHA-256
  \texttt{\seqsplit{9d3c810d0d72253b06dcefe03f7c26cb78ddba75b5d957bf13857072c951d479}},
  embedded \texttt{graphs\_sha256}
  \texttt{\seqsplit{dcbefa36a68a52458ec92ecba79fc0e98fb1bfcf2f8e39508bcfdb8e83810d7f}}).
\item
  \textbf{Finite witnesses and concrete broom verifier:} 230 exact
  rational witness certificates (\texttt{artifacts/witnesses/}), the
  JGAA Figure 4a fixtures (\texttt{data/fixtures/}), and the companion
  script
  (\texttt{\seqsplit{artifacts/families/verify\_broom\_k2\_unified.py}})
  for all ten concrete instances and the formal-family checks in
  Sections S1--S2 of the supplement.
\item
  \textbf{Pair lookahead
  (\texttt{\seqsplit{artifacts/families/verify\_pair\_lookahead.py}}).}
  Use \texttt{-\/-stage\ 1,2} for the cross-checks, the tip-leaf bound
  tests, and the complete first-batch scans on the seven smaller
  instances. Use \texttt{-\/-stage\ 6\ -\/-json\ pair-results.json} for
  the named exact comparisons and conditional bounds. The exploratory
  large-family search (\texttt{-\/-stage\ 3\ -\/-k\ 3\ -\/-d\ 50}, or
  other parameters) covers a subset of the first-batch pool. The JSON
  files in \texttt{artifacts/families/} contain the exact published
  outputs.
\item
  \textbf{Scaling sequence
  (\texttt{\seqsplit{artifacts/families/verify\_scaling\_sequence.py}}).}
  Reproduce Section 6.4 with \texttt{-\/-json\ scaling.json} to save the
  exact fractions. The script cross-checks against the frozen dense
  evaluator at \(d=2\) and \(d=3\).
\item
  \textbf{Figure 4a (\texttt{scripts/audit\_figure4a.py}).} Reproduce
  the exact labeled edit search starting from the as-drawn fixture.
\item
  \textbf{Manuscript PDF.} Run \texttt{bash\ manuscript/build\_pdf.sh}
  with Pandoc, XeLaTeX, TikZ, and DejaVu Sans Mono.
\end{enumerate}

The independent certificate replay checks costs and listed traces. The
frozen verifier validates the full certificates.

Fetch the pinned Mathlib build cache, then run the release checks, a
fresh atlas sweep, and the Python suite.

\begin{Shaded}
\begin{Highlighting}[]
\ExtensionTok{uv}\NormalTok{ sync }\AttributeTok{{-}{-}locked}
\KeywordTok{(}\BuiltInTok{cd}\NormalTok{ lean }\KeywordTok{\&\&} \ExtensionTok{lake}\NormalTok{ exe cache get}\KeywordTok{)}
\ExtensionTok{uv}\NormalTok{ run }\AttributeTok{{-}{-}locked}\NormalTok{ python3 scripts/verify\_release.py }\AttributeTok{{-}{-}with{-}baseline} \AttributeTok{{-}{-}with{-}pytest}
\end{Highlighting}
\end{Shaded}

\end{document}